\documentclass[aps,prl,reprint,superscriptaddress,footinbib]{revtex4-1}
\usepackage[T1]{fontenc}
\usepackage[utf8]{inputenc}
\usepackage{amsmath,amssymb,graphicx,bm}
\usepackage[colorlinks=true,linkcolor=blue!45!black,citecolor=blue!45!black,urlcolor=blue!45!black]{hyperref}
\usepackage{xcolor}
\usepackage{tikz} 
\usetikzlibrary{arrows.meta}
\graphicspath{{figures/}}
\newcommand{\dd}{\mathrm d}
\newcommand{\ii}{\mathrm i}

\newcommand{\beik}{b_{\rm eik}}
\hypersetup{pdftitle={Black Hole Scales in the Gravitational S-Matrix},
	pdfauthor={Diptarka Das; Aninda Sinha}}

\begin{document}
	\title{Black Hole Scales in the Gravitational S-Matrix}
	\author{Diptarka Das}
	\affiliation{Department of Physics, Indian Institute of Technology Kanpur,
		Kanpur 208016, India}
	\author{Aninda Sinha}
	\affiliation{Centre for High Energy Physics, Indian Institute of Science,
		C.\ V.\ Raman Avenue, Bangalore 560012, India}
	\affiliation{Quantum Horizons Alberta, Department of Physics and Astronomy,
		University of Calgary, Canada}
	\date{\today}
	\begin{abstract}
		We bootstrap maximally supersymmetric graviton amplitudes in 9 to 11
		dimensions. With no black hole input, they match Einstein's eikonal phase at
		large impact parameter and absorb where a black hole would capture light.
		Slightly closer in, the gravitons return almost fully. Closer still,
		absorption recurs in a ladder of bands with a discrete scale symmetry, each
		at about half the impact parameter of the last. New numerical simulations of
		head-on collapse at the threshold of black hole formation show such a
		symmetry with a similar ratio, linking the S-matrix bootstrap to numerical
		relativity.
	\end{abstract}
	\maketitle
	\raggedbottom
	\clubpenalty=10000
	\widowpenalty=10000

\begin{figure*}[t]
		\centering
		\includegraphics[width=.88\textwidth]{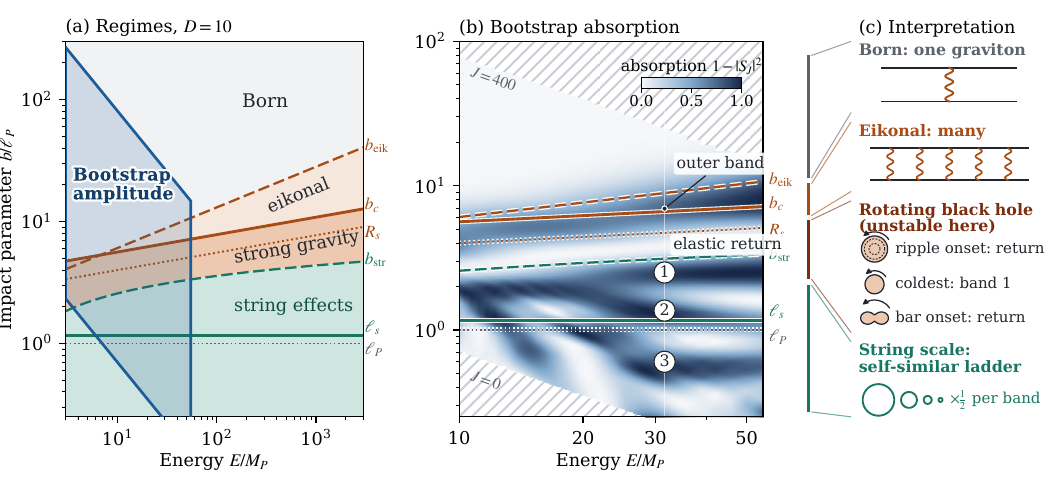}
		\caption{(a) Regimes of graviton scattering in $D=10$. Lines: $\beik$,
			where the eikonal phase of Eq.~\eqref{eq:eikonal} reaches one; 
			$b_c$, inside
			which a black hole of mass $E$ captures light; its Schwarzschild radius
			$R_s$; the string spreading radius $b_{\rm str}=\ell_s\sqrt{\ln(\ell_s^2s)}$, shown as a reference scale, and
			the string length $\ell_s$ at a reference type IIB coupling $g_s=0.549$; the Planck length
			$\ell_P$. The blue window is covered by the bootstrap amplitude
			($0\le J\le400$, $s\le3000$). (b) Absorption of the bootstrap amplitude
			inside the window (interpolated between the even $J$ and the energies at
			which it is computed), with the same lines. Labels mark the outer
			absorption band, the elastic return and the inner bands 1--3 at the
			reference energy; hatching marks the region outside the computed partial waves. (c) What approximately sets each range: exchange of one graviton, of many, the special spins of a rotating black hole (its coldest point and the onsets of its bar-shaped and axisymmetric instabilities, each of which persists at higher spin; the bar onset is computed here with the method of Ref.~\cite{Santos2026}), and a self-similar ladder near the string scale.}
		\label{fig:map}
	\end{figure*}

	What happens when two gravitons collide far above the Planck energy? The
	answer depends on the impact parameter $b$, and each range of $b$ is
	understood through a different approximation
	[Fig.~\ref{fig:map}(a)]. Far apart, a single graviton is exchanged (Born).
	Closer, inside the eikonal radius $\beik$, many are, and the exchanges
	resum into a classical deflection (eikonal)
	\cite{tHooft1987,ACV1987,KabatOrtiz1992,DiVecchia2024}. Closer still, at impact parameters of order the Schwarzschild radius $R_s$,
	classical gravity predicts black-hole formation
	\cite{EardleyGiddings2002,YoshinoNambu2003,YoshinoRychkov2005}.
	Thorne's hoop conjecture gives the intuition: a horizon can form when energy is compressed to its gravitational scale in every direction~\cite{Thorne1972}. A useful benchmark is $b_c$, the critical impact parameter for light capture by a black hole of mass $E=\sqrt{s}$.  At such small impact
	parameters, the two gravitons should rarely come back out
	\cite{GiddingsPorto,GiddingsScattering2010}. At the shortest distances,
	inside the radius over which a string spreads at that energy, $b_{\rm str}=\ell_s\sqrt{\ln(\ell_s^2s)}$ \cite{ACV1987}, stringy effects, or
	whatever completes gravity, take over. No single calculation crosses these
	boundaries, because each approximation is an expansion that fails at the
	next one: the Born series in the eikonal phase, which breaks down at
	$\beik$; the eikonal in powers of $R_s/b$; and classical gravity in powers
	of $\ell_s$ over the curvature radius.

	The S-matrix bootstrap can surmount this problem. It constrains
	two-to-two amplitudes using unitarity, crossing symmetry and analyticity
	\cite{Guerrieri2021,Guerrieri}, and is complementary to the bounds that
	causality and dispersion relations place on gravitational amplitudes
	\cite{CaronHuot2021,CaronHuot2023,HaringZhiboedov2024,DasSinha2026}. Here we impose
	maximal supersymmetry and graviton exchange at long distance with Newton's
	constant $G_D$; no black hole, horizon, temperature or string is put in. Among the allowed amplitudes we take the extremal
	one, which minimizes the coefficient $\alpha$ of the leading correction to
	Einstein gravity. Ref.~\cite{Guerrieri} bounded $\alpha$; here we resolve the partial waves of the extremal amplitudes at high energy. We fix only the graviton pole~\cite{HaringZhiboedovPole}; nevertheless, in $D=10$ this minimum lies within $0.4$--$21\%$ of its value in type IIB string theory, depending on the truncation, and the next coefficient agrees with its string value within the accuracy of our fits~\cite{supp}. Figure~\ref{fig:map}(a)
	shows the window they cover: it reaches every regime, at energies up to
	$55$ Planck masses. Inside the capture radius the amplitudes show a ladder
	of absorption bands with a discrete scale symmetry, each band at about
	half the impact parameter of the one before. Such a symmetry, known as
	discrete self-similarity in general relativity, appears with a similar
	ratio in numerical simulations of the vacuum Einstein equations at the
	threshold of black hole formation, which we carry out. Our findings thus
	link two fields that have had little contact so far.

	\emph{Reading the amplitude.---}
	We expand the amplitude in partial waves of angular momentum $J$. With maximal supersymmetry one function gives all two-to-two amplitudes of the graviton multiplet, and unitarity is a condition on its partial waves \cite{Guerrieri2021}. At center-of-mass
	energy $E=\sqrt s$ each has one complex number $S_J(s)$ in the unit disk:
	$S_J=1$ if nothing happens, and
	\begin{equation}
		A_J=1-|S_J|^2
		\label{eq:absorption}
	\end{equation}
	is the probability that the two gravitons, in the partial wave of spin
	$J$, do not come back as two gravitons, which we call absorption. 
	Angular momentum   translates into
	impact parameter as $b=2\ell/E$ with $\ell=J+(D-3)/2$
	\cite{ChenCausality2022,CaronHuotPW2023}. We use Planck units, $16\pi G_D=(2\pi)^{D-3}$,
	and solve in $D=9$, 10 and 11 in an identical way. These are the dimensions in which the problem is posed without further input: there is no maximal supergravity above eleven, and in eight or fewer the one-loop term enters at or before the order of $\alpha$ and must be supplied (see the Outlook). The amplitudes are truncated expansions; different bases (truncations) are compared for $D=10$ in the End Matter, and their accuracy is documented in Ref.~\cite{supp}. 

\begin{figure*}[t]
		\centering
		\includegraphics[width=\textwidth]{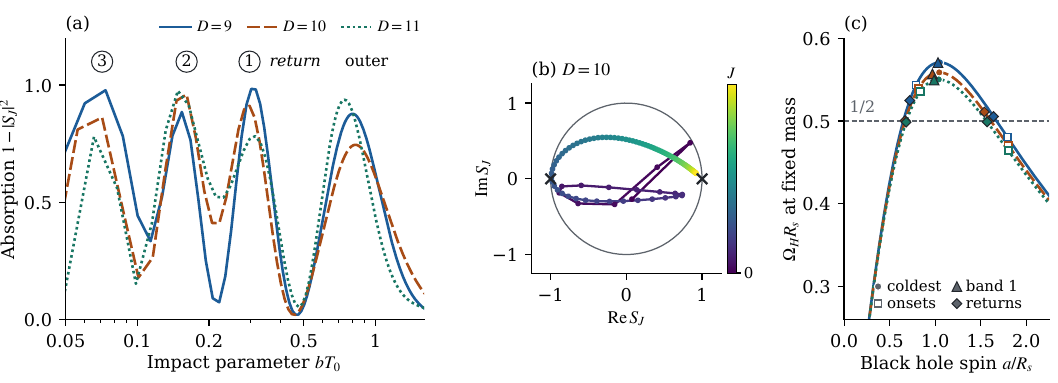}
		\caption{The reference energy $s=996.58$. (a) Absorption against impact
			parameter in units of $1/T_0$, on a logarithmic scale, in $D=9$, 10, 11:
			the outer band, the elastic return and the inner bands 1--3, which are
			roughly evenly spaced. (b) Path of $S_J$ in the complex plane as $J$ decreases
			($D=10$). Crosses mark $S=+1$ (no scattering) and $S=-1$. (c) Horizon angular velocity of a singly spinning Myers--Perry black hole of mass $E$ against its spin. Circles: the coldest black hole. Open squares: onset of the bar-mode and of the first axisymmetric instability. Triangles: the first inner band. Diamonds: the two elastic returns.}
		\label{fig:pattern}
	\end{figure*}

	\emph{The pattern.---}
	Figure~\ref{fig:map}(b) shows the absorption in $D=10$. Coming in from
	large $b$ there is a broad \emph{outer band} of absorption, then a narrow
	range where absorption vanishes, the \emph{elastic return}, and then a
	sequence of \emph{inner bands}, numbered 1, 2, 3 inward. The same sequence
	appears in all three dimensions [Fig.~\ref{fig:pattern}(a)] and in all
	three truncations. None of it is put into the trial form of the amplitude: the bands are carved out
	as the optimization approaches the minimum of $\alpha$~\cite{supp}.

	Our strategy follows Fig.~\ref{fig:map}. The radii $\beik$, $b_c$, $R_s$ and the string spreading radius $b_{\rm str}$ are benchmarks: at our energies they are ordered $\beik > b_c > R_s > b_{\rm str}$ with adjacent radii less than a factor of two apart, and tidal excitation of strings may set in outside $b_{\rm str}$ \cite{GiddingsGrossMaharana2007}. The first three follow from the gravitational formulas
			at the chosen $E$ and $G_D$, and the fourth from the reference string
			length~\cite{supp}.  We test the amplitude against Einstein gravity from the outside in: the outer band and the elastic return lie outside $b_{\rm str}$, the first inner band at about that radius and bands 2 and 3 inside it, where the agreement can be approximate at best.

	\emph{Far away: Einstein's eikonal.---}
	At large $b$ the amplitude should reduce to resummed graviton exchange,
	$S_J\simeq e^{2\ii\delta(s,b)}$ at $b=2\ell/E$.
	Its phase is fixed by
	$G_D$ alone \cite{KabatOrtiz1992,DiVecchia2024}: it is the Fourier
	transform over the $D-2$ transverse directions of the one-graviton
	amplitude, $T\simeq8\pi G_Ds^2/q^2$ at small momentum transfer $q$,
	\begin{equation}
		2\delta(s,b)=\frac1{2s}\!\int\!\frac{\dd^{D-2}q}{(2\pi)^{D-2}}\,
		e^{\ii\mathbf q\cdot\mathbf b}\,T
		\overset{b\rightarrow\infty}{\simeq} \frac{G_Ds\,\Gamma(\tfrac{D-4}2)}{\pi^{(D-4)/2}b^{D-4}},
		\label{eq:eikonal}
	\end{equation}
	and we define the eikonal radius $\beik$ by $2\delta(s,\beik)=1$. At
	$s=996.58$ the bootstrap phase $\arg S_J$ agrees with
	Eq.~\eqref{eq:eikonal} within $10\%$ in all three dimensions, at every
	impact parameter from $4R_s$ out to the largest at which the phase is
	resolved, with no parameter
	adjusted~\cite[Fig.~S1]{supp}. Toward $2$--$3\,R_s$ the phase falls below the eikonal value and absorption appears.

	\begin{table}[tb]
		\centering\footnotesize
		\begin{tabular}{l@{\quad}ccc}
			\hline\hline
			& in $R_s$ & in $\beik$ & in $1/T_0$\\
			\hline
			Outer band, position & $36\%$ & $14\%$ & $10\%$\\
			Elastic return, position & $27\%$ & $4\%$ & $5\%$\\
			Inner band 1, position & $29\%$ & $6\%$ & $6\%$\\
			Complex $S_J$, rms difference & $0.49$ & $0.23$ & $0.18$\\
			\hline\hline
		\end{tabular}
		\caption{Which unit of length makes $D=9$, 10 and 11 agree. First three
			rows: spread of the position of a feature across the three dimensions at
			$s=996.58$ when measured in the unit shown. Last row: root-mean-square
			difference of $S_J$ between dimensions over 1,354 points $(s,J)$ when
			energies are matched in that unit; it is $0.35$ with no rescaling.}
		\label{tab:ruler}
	\end{table}

	\emph{The outer band.---}
	Absorption reaches one half at an eikonal phase $2\delta=0.8$--$2.2$. Its maximum lies
	further in, near the capture radius $b_c$ \cite{Cardoso2009}, 
	\begin{equation}
		\begin{split}
			R_s^{D-3}&=\frac{16\pi G_DE}{(D-2)\Omega_{D-2}},\\
			b_c&=R_s\Big(\frac{D-1}2\Big)^{1/(D-3)}\Big(\frac{D-1}{D-3}\Big)^{1/2},
		\end{split}
		\label{eq:rs}
	\end{equation}
	with $R_s$ its Schwarzschild radius, to about $15\%$ in each dimension. 

	Which length sets the scale? Within one dimension $R_s$, $b_c$ and $1/T_0$ are proportional, but across $D=9$, 10 and 11 they can be told apart (Table~\ref{tab:ruler}). In units of the inverse Hawking temperature of that black hole,
\begin{equation}
 \frac1{T_0}=\frac{4\pi R_s}{D-3},
 \label{eq:temperature}
\end{equation}
or of $\beik$, the three dimensions agree to $4$--$14\%$; in units of $R_s$ they disagree by $30\%$. At the reference energy $\beik$ and $1/T_0$ differ by only $4$--$9\%$, so the data do not choose between them; following one feature to higher energy, where the two grow apart, would. We use $T_0$ only as a unit. The whole profile also moves with energy as a gravitational length does: a feature at fixed $b/R_s$ has $\ell\propto s^p$ with $p=(D-2)/2(D-3)$, and the best-fit exponents, $0.58$--$0.64$, are closer to these ($0.56$--$0.58$) than to that of a fixed length ($0.5$)~\cite{supp}. 

	\emph{Inside the capture radius: a full return.---}
	At $bT_0\simeq0.47$, about $0.75$--$1.0\,R_s$, absorption nearly
	vanishes. Figure~\ref{fig:pattern}(b) shows that the partial wave there
	is not near $S_J=1$ but near $S_J=-1$: the two gravitons come back with
	almost unit probability and reversed sign. At the sampled $J$ nearest to the return, $|S_J|^2=0.947$--$0.9998$ and the phase lies within $0.054\pi$ of $\pi$ in our six solutions~\cite{supp}.

	This is not what a black hole does. A non-rotating black hole of this mass has an
	entropy above 200: whatever enters its capture radius should be absorbed,
	and what little returns should do so after a time of order $R_s$
	\cite{GiddingsPorto}. Here the return is almost complete, and it is
	prompt. The time delay of the elastic part of a wave packet at fixed $J$,
	$\tau_{\rm el}=\partial_E\arg S_J$ \cite{Smith1960,Camanho2016}, is about $1\%$ of the light-crossing time $R_s$ in the three $D=10$ truncations,
	and even at the absorption bands it stays an order of magnitude below
	$R_s$~\cite{supp}. The return is also coherent. Followed inward from
	large $J$, $S_J$ leaves $+1$, passes near the origin at the outer band,
	reaches $-1$, and passes near the origin again at the first inner band on
	its way back [Fig.~\ref{fig:pattern}(b)]: the two bands and the return between them are one cycle of
	a single smooth curve; up to the return the phase has grown by only $\pi$. At the return this is only
		$1$--$5\%$ of the eikonal phase obtained by extrapolating
		Eq.~\eqref{eq:eikonal} to the same impact parameter~\cite{supp}.

	This suggests a few broad, coherent states that couple directly to the
	two-graviton channel, without the dense set of states a black hole of
	that mass would have. Borrowing a term from nuclear reactions
	\cite{Feshbach1967}, we call them \emph{gravitational doorway states}. A
	two-level system that converts coherently into another state and back,
	returns with exactly this sign; we do not identify the other state, nor
	say how long the absorbed part lives.

	\emph{Rotation: where the doorway states sit.---}
	The interior does not behave as a black hole, yet its features sit at the scales of one. A collision at impact parameter $b$ carries angular momentum $J$, and the reference geometry with that energy and angular momentum is a black hole rotating in the scattering plane, the singly spinning Myers--Perry solution \cite{MyersPerry1986}. We use it as a map of where the geometry changes character, with no claim that it forms. Such a black hole has three special spins, and each has a feature of the amplitude near it [Figs.~\ref{fig:map}(c) and \ref{fig:pattern}(c)]. As it spins up at fixed mass it first cools and then heats up again \cite{EmparanMyers2003}. The first inner band lies at the coldest point, to within $9\%$ in all our solutions. There the entropy grows fastest with energy; we suggest that this is why absorption peaks there. That point is at $bT_0=0.31$--$0.33$ in the three dimensions but at $0.51$--$0.64\,R_s$, which is why the temperature, and not the Schwarzschild radius, aligns the dimensions in Table~\ref{tab:ruler}. On either side of it the black hole becomes unstable: to a bar-shaped deformation beyond $a/R_s\simeq0.8$, and to axisymmetric ripples of its horizon beyond $a/R_s\simeq1.8$ \cite{EmparanMyers2003,Dias2010}. The bar onset was known up to eight dimensions \cite{ShibataYoshino2010,DiasHartnettSantos2014}; solving the separated perturbation equations of Ref.~\cite{Santos2026}, we find it at $a/R_s=0.79$, $0.82$, $0.83$ in $D=9$, 10, 11~\cite{supp}. For $b\gtrsim0.4\,R_s$, that is at the outer band, the principal return and the first inner band, a black hole carrying the full energy and angular momentum is therefore not a stationary end state even classically. The two elastic returns lie near the two onsets, where the horizon angular velocity satisfies $\Omega_HR_s\simeq\tfrac12$ ($0.49$--$0.54$ in all our solutions). At an onset the marginal deformation is stationary with respect to the horizon, which then neither absorbs nor amplifies it; we suggest that the collision returns elastically there because the geometry can deform along this one direction and come back. As $D\to\infty$ the bar onset, the coldest point and the largest possible value, $\Omega_HR_s=\tfrac12$, coincide \cite{SuzukiTanabe2015,AndradeEmparanLicht2018}; in $D=9$--$11$ they separate, with the coldest point between the two spins. The correspondence is suggestive, not derived~\cite{supp}.

	\begin{figure*}[t]
		\centering
		\includegraphics[width=\textwidth]{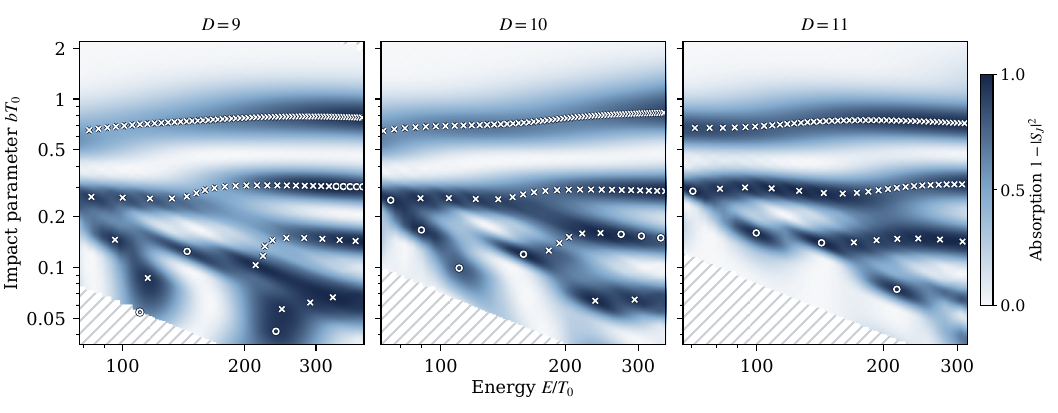}
		\caption{Gravitational doorway states. Absorption in $D=9$, 10 and 11, with
			energy and impact parameter both measured in units of the Hawking
			temperature $T_0$. Symbols: zeros $s_z$ of $S_J(s)$ continued to complex energy, placed at
			$E=\sqrt{{\rm Re}\,s_z}$ and $b=2\ell/E$ (crosses: ${\rm Im}\,s_z>0$; circles: ${\rm Im}\,s_z<0$;  where a line
			changes from one to the other the zero is on the real axis and
			absorption is total). They line up along the bands, at the same
			$bT_0$ in the three dimensions. Hatching: outside the computed partial
			waves.}
		\label{fig:res}
	\end{figure*}

	\emph{The doorway states as resonances.---}
	Continued to complex energy from the physical region, each $S_J(s)$ has
	zeros $s_z$. For purely elastic scattering a zero mirrors a pole of
	the amplitude continued through the real axis, the usual signature of a resonance, and we use the zeros in that sense (for resonances in black hole formation see
	Ref.~\cite{GiddingsSrednicki2008}). Figure~\ref{fig:res} marks the zeros we find on the absorption in
	the three dimensions. They line up along the bands, at $bT_0\simeq0.78$, $0.30$ and $0.15$ for the outer band and bands 1 and 2, the same in the three dimensions to $8\%$. The zeros lie at $|{\rm Im}\,s_z|/{\rm Re}\,s_z\sim0.1$--$0.4$, which for isolated resonances would mean broad states; on the inner
	bands some cross the real axis, where absorption is total. For an
	isolated resonance the zero lies above the real axis when decay back to
	two gravitons is faster than decay to everything else, and below it
	otherwise (crosses and circles in Fig.~\ref{fig:res}); the outer band is
	of the first kind throughout. 
	The zeros also set the elastic time delay~\cite[Fig.~S3]{supp}; their imaginary parts depend on the truncation more than their positions do.

	Averaged over $b<b_c$ the absorption is about one half in all our solutions. The outer band and the first inner band are about half as wide as their energy (median $E/\Delta E=2.0$--$2.7$ at fixed $J$), so the ladder is only just resolved~\cite{supp}. The line of the outer band continues down to a
	$J=0$ state at $s\simeq3$, which resembles the scalar resonance
	of single graviton exchange made unitary \cite{Blas2022,BlasJHEP2022}. We find no towers of states of different spin at a common mass, and no sequences with spin rising linearly with $s$,
	of the kind a weakly coupled string would give. Nor do we see the smooth absorption that overlapping levels would give: at the elastic returns absorption falls to a few percent. It remains open whether the doorway states couple to a dense spectrum of black-hole microstates at higher energies or in amplitudes away from the bootstrap extremum.

	\emph{The ladder.---}
	Further in, the bands are roughly evenly spaced on a logarithmic scale
	[Fig.~\ref{fig:pattern}(a)]: each lies at about half the impact parameter
	of the previous one. With $b_n$ the impact parameter of band $n$, the mean contraction per band,  $\sqrt{b_3/b_1}$, is $0.4$ to $0.5$ in the three dimensions, for the absorption bands and for the elastic returns alike, and across the $D=10$ truncations.

	\begin{figure}[tb]
		\centering
		\includegraphics[width=\columnwidth]{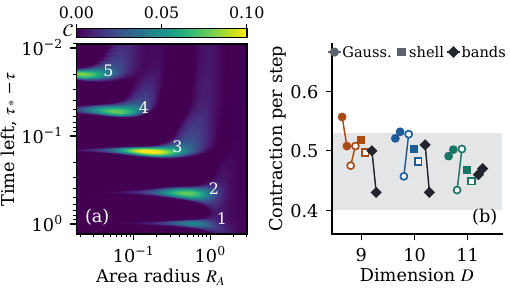}
		\caption{The ladder in the simulations and in the amplitudes. (a)
			Compactness $\mathcal C$ of closed surfaces of area radius $R_A$ about the
			center of the $D=10$ simulation, against the central proper time left
			before the accumulation time $\tau_*$; $\mathcal C=1$ on a marginally trapped surface. Numbers label successive foci. (b) Contraction per step, single steps. Simulations: incoming impact parameter of light rays that turn at one (filled) and three (open) focal widths; joined circles, first and second steps of the Gaussian profile; squares, second step of the shell. Bootstrap (joined diamonds): the two steps between the inner bands; shaded, the range of these steps in all six solutions~\cite{supp}.}
		\label{fig:link}
	\end{figure}

	\emph{Collapse at the threshold: new Einstein evolutions.---}
	Remarkably, classical gravity knows such ladders. Initial data tuned to the threshold
	of black hole formation do not collapse at once. They focus, partly
	disperse and focus again, each time as a smaller copy of the previous one \cite{Choptuik1993,GundlachMartinGarcia2007,SorkinOren2005}.
	The evolution approaches a discretely self-similar critical solution on the boundary between dispersal and black hole formation: with $\tau_n$ the central proper time of the $n$th focus and $\tau_*$ the accumulation time, $\tau_*-\tau_{n+1}=e^{-\Delta}(\tau_*-\tau_n)$, and every length shrinks by the same factor. The factor depends on the matter and the symmetry, and in the best-studied cases the starting data are forgotten near the threshold. For vacuum gravity with the symmetry of a head-on collision (rotations about the collision axis and reflection through the transverse plane) we know of no such evolution above four dimensions, so we computed it in $D=9$, 10 and 11 \cite{AbrahamsEvans,BizonD5,Bizon}. Nothing collides: the initial data are a pulse of gravitational waves, a Gaussian or an imploding shell. We tuned them to the threshold and traced light rays from infinity to each successive focus (Fig.~\ref{fig:echo}, End Matter).
	The waves focus five times, alike in the three dimensions [Fig.~\ref{fig:echo}(c)]. From one focus to the next the focal width shrinks to about $0.3$ of its value, the interval of proper time at the center to about $0.37$, and the impact parameter of the rays, the quantity to compare with the bands, to about one half: single steps of $0.4$ to $0.6$, against $0.4$ to $0.5$ for the bands [Fig.~\ref{fig:link}(b)].
	The compactness of spheres around the center, which equals one on a marginally trapped surface, peaks once per focus at a radius that shrinks from focus to focus, and is small in between [Fig.~\ref{fig:link}(a)]. We read these as the scales at
	which the geometry has the greatest propensity to form a trapped surface; that absorption is strongest there is our hypothesis. Two different initial
	profiles give the same ratio. Such independence of the starting data
	is what would be needed for a classical wave to stand in for two gravitons. For
	axisymmetric vacuum waves in four dimensions it has been questioned
	\cite{Baumgarte2023}, although the reported periods  give a narrow range, $e^{-\Delta}\simeq0.55$--$0.61$ \cite{AbrahamsEvans,Baumgarte2023}. The evolved waves carry no angular momentum, and
	the rays are probes.

	\emph{Where Einstein's ladder must fail.---}
	Vacuum gravity has no scale but $R_s$, so its ladder is rigid: every member sits at a fixed fraction of $R_s$ at all energies. The ladder  of the amplitudes is not. The first inner band nearly complies, moving by $5$--$15\%$ over a factor of five in $s$; the deeper bands fall in units of $R_s$, in every truncation at least one of them faster than even a fixed length would~\cite[Table~S9]{supp}.

	The deeper bands are where Einstein gravity is expected to fail. Higher-curvature corrections grow relative to the Einstein terms as $(\ell_s/r)^6$ with the local curvature radius $r$: by $e^{6\Delta}\simeq56$ per focus in the radial control of the End Matter ($\Delta\simeq0.67$), and by several hundred or more in the collision evolutions if the curvature radius contracts as the focal width does.  They are of order one within a few foci, at curvature radii of a few string lengths, and the inner bands have impact parameters of that order (Fig.~\ref{fig:map}). Einstein's ladder would continue to a singularity. That of the amplitudes does not follow it there: the first band ratio, $b_2/b_1$, is close to the contraction measured in the Einstein evolutions, the second, $b_3/b_2$, is lower in three of our six solutions, and bands persist at impact parameters below the string and Planck lengths. We read these departures as the amplitude's response to the physics that resolves the singularity. Whether that reading is right, and why the step changes so little where corrections of order one are expected, is open.


\emph{Outlook.---}
	A graviton amplitude built only from general principles is organized by
	the scales of a black hole: the radius at which it captures light, its
	inverse temperature, and the special spins of its rotating cousin, a black hole that would be unstable there. Inside, it is not black: it shows a few
	doorway states, arranged in a ladder like that of gravitational collapse. This suggests a new use for scattering amplitudes, as a laboratory
	for gravitational collapse and for what stands at the door of a black
	hole.

	Each side has work to do. For the bootstrap, the challenge is the semiclassical regime: energies and spins high enough that $\beik$ separates from $R_s$ and the phase is large. There the absorption, an order-one function of $b/R_s$, should be fixed by Einstein gravity, whereas the elastic phase is shifted by string corrections that grow with energy~\cite{supp}, and one can ask whether the dense states of a black hole arise behind the doorway states. For numerical relativity, the task is to establish the critical solution with the symmetry of a head-on collision above four dimensions, to evolve collisions at finite impact parameter, and to include the leading higher-curvature corrections, which would show what string physics does to the discrete self-similarity.

	We expect the same organization in lower dimensions: a first calculation in $D=8$ with the
	one-loop term included, at lower truncation order, shows the same
	sequence, with its principal band at the same place in units of $1/T_0$
	as in $D=9$--$11$ at that order \cite{StringBootstrapLowD}.

	That the contraction per band changes so little from $D=9$ to 11 suggests that it is approximately protected. We conjecture that it is fixed by the two-dimensional longitudinal sector of high-energy gravitational scattering, which has a topological description \cite{VerlindeVerlinde1992} (after 't~Hooft \cite{tHooft1987}) and into which the dimension enters only through the transverse directions.

	\emph{Acknowledgments.---}We are especially grateful to Robert Myers for
	extensive discussions and suggestions. We also thank Arhum Ansari, Simon Caron-Huot, Saptaswa Ghosh, Arnab Saha and Pedro Vieira for
	discussions. AS and DD acknowledge support from ANRF grant
	ANRF/ARG/2025/001338/PS. AS also acknowledges support from a J.~C.~Bose
	grant ANRF/JBG/2026/000064/PS and from a Quantum Horizons Alberta senior
	fellowship.

	\emph{Data availability.---}The partial waves, the records of the
	Einstein evolutions and the scripts that produce the figures and tables
	are available from the authors on request and will be posted at the
	\href{https://github.com/diptarkadas/blackholes}{GitHub repository} with the published version.

	{\emph{AI statement.---} The numerical coding and draft-preparation workflow made use of AI coding and reasoning assistants, including OpenAI Codex and ChatGPT and Anthropic's Claude, under human supervision. All physics assumptions, numerical choices, and conclusions are the responsibility of the authors.}
	\bibliographystyle{apsrev4-1}
	\bibliography{references,references_added,internal_method_refs}

	\section*{End Matter}


	\emph{A. The bootstrap amplitudes.---}
	Maximal supersymmetry leaves one function $F(s,t,u)$, with
	$F=1/(stu)+\alpha+\ldots$ at low energy \cite{Guerrieri}. It is analytic
	except on cuts along the physical energies, so we expand it in variables
	that map the cut plane to the unit disk,
	\begin{align}
		\rho_m(w)&=\frac{\sqrt{s_m}-\sqrt{-w}}{\sqrt{s_m}+\sqrt{-w}},\nonumber\\
		F&=\frac1{stu}+\sum_m\prod_{w=s,t,u}\!\![1+\rho_m(w)]^2P_m ,
		\label{eq:ansatz}
	\end{align}
	where $P_m$ is a symmetric polynomial in $\rho_m(s),\rho_m(t),\rho_m(u)$.
	The scales $s_m$ are numerical choices. Unitarity, $|S_J|\le1$, is imposed
	on the 201 even partial waves with $J\le400$ at several hundred energies, and
	$\alpha$ is minimized by semidefinite programming, a convex optimization,
	in arithmetic of 512--768 bits. The solutions in $D=9$, 10 and 11 that are compared across
	dimensions use one scale, $s_0=0.7$, and degree 28. In
	$D=10$ we add two truncations with three further blocks of degree 8: one with the extra scales close to $s_0$ and one with them
	spread over four orders of magnitude. With the one-scale
	$D=10$ solution recomputed on a finer grid of energies, this makes the
	six solutions referred to in the text. The three $D=10$ truncations
	reach $\alpha=0.1686$, $0.1385$ and $0.1433$, against $0.1389$ for the
	type IIB minimum. Each is the extremal amplitude of its own truncation,
	not an approximation to a common limit, and the differences between them
	are therefore of physical interest.

	\begin{figure*}[t]
		\centering
		\includegraphics[width=.86\textwidth]{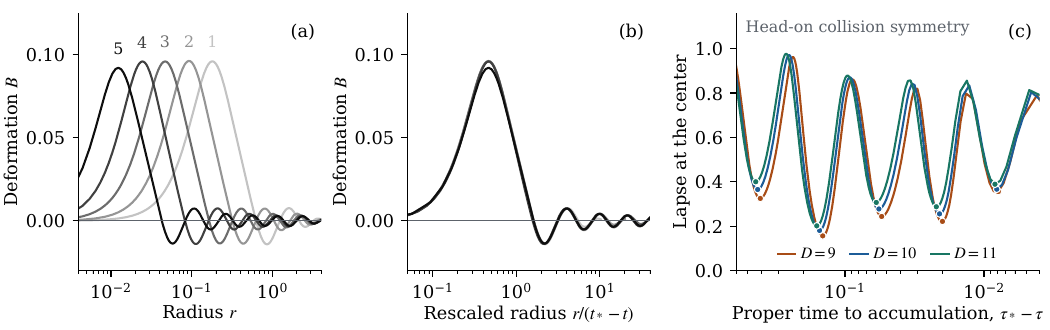}
		\caption{Vacuum gravity at the threshold of collapse. (a), (b) Radial
			control in $D=9$ (sphere deformed along one circle direction, its Hopf fibre): the deformation
			$B$ at five times one period $\Delta$ apart, against radius and against
			$r/(t_*-t)$, where the profiles coincide; $t_*$ and $\Delta$ come from
			the timing alone. (c) New evolutions with the symmetry of a head-on
			collision in $D=9$, 10, 11: the lapse at the center (the rate of a clock
			there relative to one far away) against the proper time left before the
			accumulation time $\tau_*$. Each dip is a focus (dots). The five foci are
			evenly spaced on the logarithmic axis, each interval about $0.37$ of the
			one before, and the three dimensions coincide.}
		\label{fig:echo}
	\end{figure*}

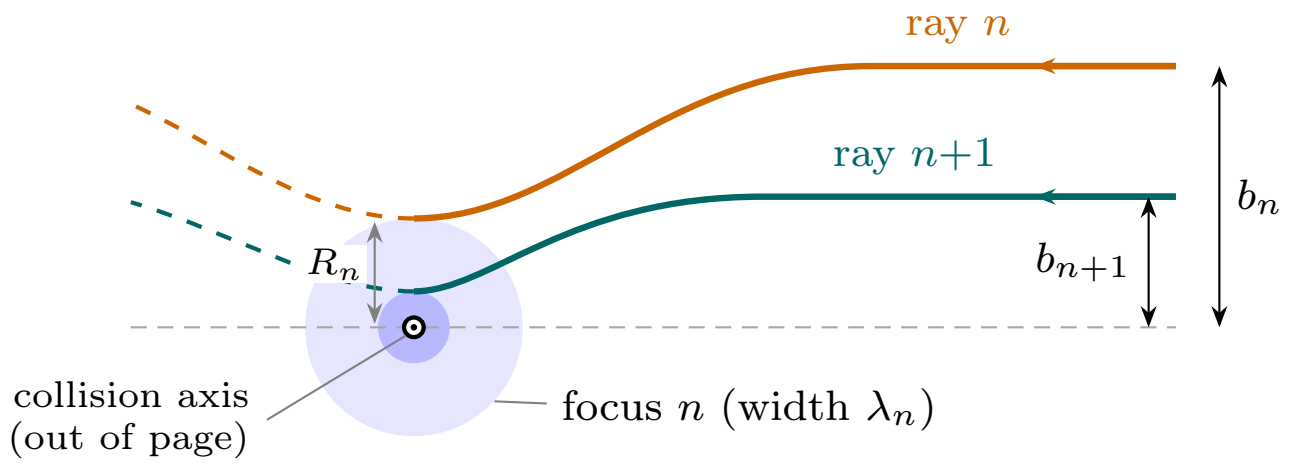
\begin{figure}[tb]
		\centering
		\begin{tikzpicture}[x=0.72cm,y=0.72cm,>={Stealth[length=4pt]},font=\footnotesize]
			\fill[blue!10] (0,0) circle (1.0);
			\fill[blue!28] (0,0) circle (0.33);
			\draw[gray!70,densely dashed] (-2.6,0) -- (7.0,0);
			\draw[thick,fill=white] (0,0) circle (0.09);
			\fill (0,0) circle (0.03);
			\draw[gray] (-0.08,-0.08) -- (-1.35,-0.85);
			\node[anchor=east,align=right,font=\scriptsize] at (-1.35,-0.85) {collision axis\\(out of page)};
			\draw[very thick,orange!80!black] (7.0,2.4) -- (4.2,2.4)
			.. controls (2.3,2.4) and (1.4,1.0) .. (0,1.0);
			\draw[very thick,orange!80!black,->] (7.0,2.4) -- (5.7,2.4);
			\draw[thick,orange!80!black,dashed] (0,1.0) .. controls (-1.0,1.0) and (-1.8,1.7) .. (-2.6,2.05);
			\draw[very thick,teal!80!black] (7.0,1.2) -- (3.2,1.2)
			.. controls (1.4,1.2) and (0.7,0.33) .. (0,0.33);
			\draw[very thick,teal!80!black,->] (7.0,1.2) -- (5.7,1.2);
			\draw[thick,teal!80!black,dashed] (0,0.33) .. controls (-0.8,0.33) and (-1.6,0.85) .. (-2.6,1.15);
			\draw[gray,<->] (-0.36,0.03) -- (-0.36,0.97);
			\node[anchor=east,font=\scriptsize,fill=white,inner sep=0.6pt] at (-0.42,0.58) {$R_n$};
			\draw[<->] (7.4,0) -- (7.4,2.4) node[midway,right] {$b_n$};
			\draw[<->] (6.75,0) -- (6.75,1.2) node[midway,left] {$b_{n+1}$};
			\node[anchor=west] at (1.2,-0.75) {focus $n$ (width $\lambda_n$)};
			\draw[gray] (1.22,-0.7) -- (0.74,-0.68);
			\node[anchor=south,orange!80!black] at (5.0,2.45) {ray $n$};
			\node[anchor=south,teal!80!black] at (4.6,1.25) {ray $n{+}1$};
		\end{tikzpicture}
		\caption{Schematic of the ray construction of End Matter B, not to scale.
			The page is the transverse plane: the symmetry axis of the evolution,
			along which a head-on collision would take place, points out of the page
			at the center. Shaded: two successive foci, which occur at different
			times and are drawn together; the inner one is about three times
			narrower. At each focus the light ray that turns at a radius $R_n$ of one
			to three focal widths is followed back to large distance (solid), where
			its impact parameter $b_n$ is read off; $b_{n+1}\simeq b_n/2$. Dashed: the
			outgoing half of each ray.}
		\label{fig:rays}
	\end{figure}

	\emph{B. Einstein evolutions.---}
	The evolutions with the symmetry of a head-on collision, rotations about
	the axis and reflection through the transverse plane, are new. The
	fields depend on time and two spatial coordinates. We evolve the
	vacuum equations in the conformal form standard in numerical relativity
	\cite{BaumgarteShapiro1999}, with maximal slicing, in $D=9$, 10, 11, for two initial wave profiles (a
	Gaussian and an imploding shell), and tune the amplitude between dispersal and
	collapse to one part in $10^6$--$10^7$. The waves focus five times [Fig.~\ref{fig:echo}(c)].
	Successive intervals of central proper time shrink to about $0.37$, the same in the three dimensions and for both
	profiles. For each focus we take the light ray in the transverse plane
	that turns there and follow it back to large distance, where its impact
	parameter is read off (Fig.~\ref{fig:rays}). 
	From one focus to the next it contracts by
	$0.4$ to $0.6$ over single steps in $D=9$--$11$
	[Fig.~\ref{fig:link}(b)], the two steps differing by less than the choice of ray does. It contracts less than the foci, whose widths shrink by about $0.3$, because a ray that turns
	at radius $R$ has $b_{\rm in}/R$ equal to its blueshift, which grows from one focus to the next. The constraint error is below $0.002$ at the early foci and
		$0.03$--$0.05$ at the last two, and is larger between foci.
		Figure~\ref{fig:link}(b) shows two successive ray-ratio measurements
		spanning three foci for the Gaussian runs and one measurement
		spanning two foci for the shell runs. The ray ratios vary by up to
		$0.05$ between grids~\cite{supp}. For the $D=10$ Gaussian run we compare the dimensionless
		extrinsic-curvature profile $K_{ij}K^{ij}(\tau_*-\tau)^2$
		along the axis and in the transverse plane. After rescaling the
		radial distances at the first focus, the profiles at the
		first and third foci differ by $4\%$ in rms. The rescaling is close
		to the ratio of the remaining proper times,
		$(\tau_*-\tau_3)/(\tau_*-\tau_1)=0.132$~\cite{supp}.

	A measure of the foci that is geometric for a given surface is the
	compactness of a closed surface $\mathcal{S}$ of area radius $R_A$,
	\begin{equation}
		\mathcal{C}(\mathcal{S}) = 1+\frac{R_A^{2}}{(D-2)^{2}}\,
		\big\langle\theta_+\theta_-\big\rangle ,
	\end{equation}
	where $\theta_\pm$ are the expansions (fractional rates of change of area) along the future-directed outgoing and ingoing light rays normal to $\mathcal{S}$, normalized as $n\pm s$ with $n$ and $s$ the unit normals to the time slice and to $\mathcal S$ within it, and the average is over its area.
	$\mathcal{C}$ vanishes for round spheres in flat space, equals
	$(R_s/r)^{D-3}$ outside a Schwarzschild--Tangherlini black hole and
	reaches one on a marginally trapped surface. Figure~\ref{fig:link}(a)
	shows it for coordinate spheres about the center in $D=10$, on the maximal slices. It peaks once per focus, with $\mathcal{C}\simeq0.08$--$0.11$ at the peaks and $\mathcal{C}\approx0$ between them; none of these surfaces is trapped, which would require $\mathcal C>1$. Between the second and third foci, where three resolutions agree, the peak radii contract by $0.33$ ($0.32$ on a second grid); the later steps give $0.34$--$0.37$. Light rays turning at these radii have impact parameters in the ratio $0.50$--$0.57$, within the range found above for rays chosen by focal width~\cite{supp}. Peak times (in central proper time) and heights agree between
	two grids to $10^{-3}$ and the radii to a few percent; the innermost peak
	lies beyond the part of the run that is converged in resolution.

	A radial problem serves as a control of accuracy: with the angular sphere deformed along one direction (its Hopf fibre) the fields depend on time and radius only. In $D=9$ five foci coincide after rescaling [Fig.~\ref{fig:echo}(a), (b)], with period $\Delta=0.670$, $e^{-\Delta}=0.51$ ($0.676$ in $D=11$; a different deformation gives $0.78$ \cite{Bizon}, so the ratio depends on the symmetry). This reduction exists only in odd dimensions and is not the symmetry of a collision, so the comparison with the bands rests on the collision evolutions.

\end{document}


\begin{center}
{\Large\bfseries Supplemental Material}\par\smallskip
{\large\bfseries Black Hole Scales in the Gravitational S-Matrix}\par\medskip
Diptarka Das and Aninda Sinha
\end{center}

\ASedit{Here we supply the calculational details that back up the findings of the Letter. Sections~\ref{sec:conventions}--\ref{sec:uv} state the findings; their limitations and the numerical checks are collected in Sec.~\ref{sec:limits}.}

\section{The amplitudes}
\label{sec:conventions}
\textbf{The outer band, the elastic return, the first inner band and a contraction of about one half from each inner band to the
next are common to all six solutions.} The positions of the deeper bands differ between them (Sec.~\ref{sec:bands}).

\textit{Conventions.}
For massless scattering $s=E^2$, $t=-s(1-\cos\theta)/2$ and $u=-s(1+\cos\theta)/2$. Maximal
supersymmetry leaves one function, $T(s,t,u)=8\pi G_Ds^4F(s,t,u)$, which we project onto
partial waves as in Ref.~\cite{Guerrieri}, with Gegenbauer index $(D-3)/2$ (the $D$-dimensional Legendre functions) and even $J$
(only even $J$ appear because $F$ is symmetric under $t\leftrightarrow u$). With
$S_J=1+\ii t_J$,
\begin{equation}
 A_J=1-|S_J|^2=2\operatorname{Im}t_J-|t_J|^2,
 \qquad b=\frac{2\ell}{E},\qquad \ell=J+\frac{D-3}{2}.
 \label{eq:partial_waves}
\end{equation}
Units are Planck units, $16\pi G_D=(2\pi)^{D-3}$, $\ell_P=1$. Unitarity is $A_J\geq0$.

\textit{What is minimized.}
At low energy $F=1/(stu)+\alpha+\ldots+\beta(s^2+t^2+u^2)+\ldots$, where the omitted terms
are threshold logarithms and higher powers~\cite{Guerrieri,Guerrieri2021}. The bootstrap
minimizes $\alpha$, the coefficient of the first correction to Einstein gravity (the $R^4$
term), over the ansatz of Eq.~(5) of the Letter.

\textit{The solutions.}
Table~\ref{tab:spectra} lists them. Each has a main block, one term of Eq.~(5) of the Letter
with a polynomial of degree $N=28$ in variables built with the scale $s_0=0.7$, with unitarity imposed for even $J\le\Jmax=400$ on a grid of energies. The
\emph{one-scale} solutions in $D=9$, 10, 11 are computed identically, following Refs.~\cite{Guerrieri2021,Guerrieri}, and are used for every
comparison across dimensions; we refer to these three, computed on 361 energies, as the
\emph{original} solutions. For $D=10$ we recomputed the one-scale truncation and two
\emph{four-scale} truncations on a finer energy grid and with a stronger form of the
angular-positivity constraint (below).
The four-scale truncations add three blocks of degree 8 at other scales, \emph{close} to
$s_0$ or spread \emph{wide}. They have the same number of coefficients, so the pair
separates where the extra functions sit from how many there are. All solutions also impose angular positivity, a consequence of unitarity that constrains the partial waves above $\Jmax$, on sampled directions. At the additional energies tested between grid points, unitarity holds to better than $1\%$ for $s\le3000$
(Sec.~\ref{sec:limits}).

\begin{table}[!htbp]
\centering\small
\begin{tabular}{@{}llcrlrr@{}}
\toprule
$D$ & Truncation & Energies & Coefficients & Further scales $s_m$ & $\alpha$ & Solver gap \\
\midrule
9  & one scale & 361 & 407 & --- & 0.24780410 & $7.91\times10^{-7}$ \\
10 & one scale & 361 & 407 & --- & 0.16851597 & $1.99\times10^{-10}$ \\
11 & one scale & 361 & 407 & --- & 0.17683671 & $1.69\times10^{-10}$ \\
10 & one scale, finer grid & 537 & 407 & --- & 0.16857376 & $2.88\times10^{-7}$ \\
10 & four scales, close & 537 & 518 & $14/45,\ 63/40,\ 14/5$ & 0.13845833 & $9.83\times10^{-11}$ \\
10 & four scales, wide & 537 & 518 & $70,\ 7000,\ 700000$ & 0.14326693 & $1.13\times10^{-10}$ \\
\bottomrule
\end{tabular}
\caption{The numerical solutions. The first three are compared across dimensions; the last three (``the three $D=10$ truncations'') test the dependence on the basis. The solver gap shows that each optimization has converged; the digits of $\alpha$ identify the solutions and are not a precision.}
\label{tab:spectra}
\end{table}

\textit{Comparison with string theory.}
In type IIB string theory $\alpha=E_{3/2}(\tau)/64$ and $\beta=E_{5/2}(\tau)/2048$ in these
conventions, with $\tau$ the complex string coupling and $E_k$ the Eisenstein series; the minimum is $\alpha=0.138949$. The three
$D=10$ truncations reach $\alpha=0.1686$, $0.1385$ and $0.1433$, that is $21\%$ above, $0.35\%$ below and $3.1\%$ above it.
The next coefficient, $\beta$, estimated from fits of the forward amplitude, lies within $10\%$ of the type IIB value.
\textbf{The low-energy coefficients come out close to those of string theory, although only the graviton pole is put in.}

\FloatBarrier
\section{Outside the capture radius: Einstein gravity and the unit of length}
\label{sec:outer}
\begin{wrapfigure}{r}{.40\textwidth}
\vspace{-10pt}\centering
\includegraphics[width=\linewidth]{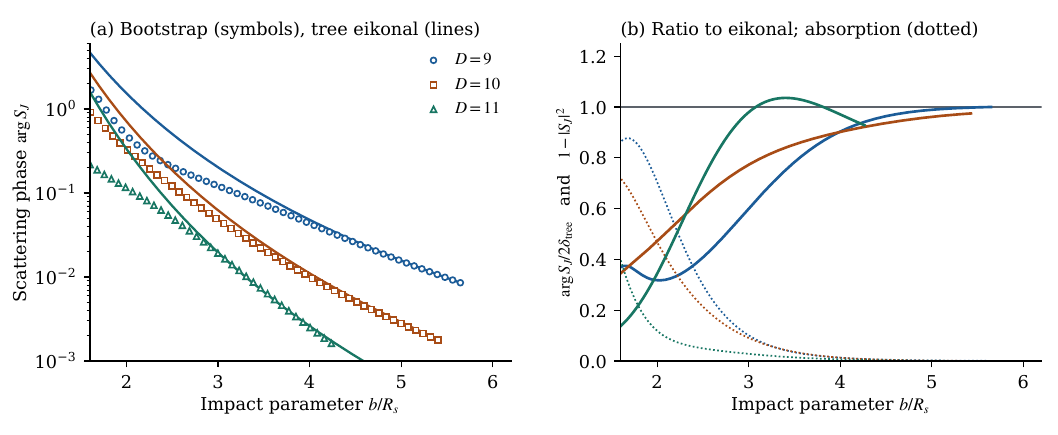}
\caption{(a) Phase of the bootstrap partial waves (symbols) and the tree-level eikonal phase
of Eq.~(2) of the Letter (lines) against impact parameter, $s=996.58$. (b) Their ratio
(solid) and the absorption (dotted).}
\label{fig:eikonal}
\vspace{-8pt}
\end{wrapfigure}
\textit{Eikonal phase.}
The phase $2\delta(s,b)$ of resummed one-graviton exchange is Eq.~(2) of the Letter, and the eikonal radius $\beik$ is where
$2\delta=1$. Figure~\ref{fig:eikonal} compares $\arg S_J$ of the one-scale solutions with it at $s=996.58$, with
$b=2\ell/E$ and nothing adjusted. \textbf{For $b\ge4R_s$ the two agree to within $10\%$ in the three dimensions.} The ratio falls
to one half at $2$--$3\,R_s$, where absorption has set in. The agreement supports the identification $b=2\ell/E$ at large $b$.

\textit{Reference lengths.}
For a Schwarzschild--Tangherlini black hole of mass $E$, $R_s$, $b_c$ and $T_0$ are given in Eqs.~(3) and (4) of the Letter,
with $b_c$ the largest impact parameter at which it captures light~\cite{Cardoso2009}. The
string lines of Fig.~1 of the Letter use $\ell_s=g_s^{-1/4}\ell_P=1.16\,\ell_P$ at a reference coupling
$g_s=0.549$ and the string spreading radius $b_{\rm str}=\ell_s\sqrt{\ln(\ell_s^2s)}$~\cite{ACV1987}. At $s=996.58$ in $D=10$:
$\beik=8.89$, $b_c=6.62$, $R_s=4.71$, $b_{\rm str}=3.12$.

\textit{Which unit aligns the dimensions (Table I of the Letter).}
Table~\ref{tab:landmarks} gives the positions of four features at $s=996.58$ and their spread across dimensions in each unit.
The outer half-absorption point is where $A_J=1/2$ on the large-$b$ side; the eikonal phase
there is $2\delta=0.89$, $0.82$, $2.24$. The last row of Table~I compares the complex $S_J$ of the three dimensions on 1,354 points $(s,J)$ in $50\le s\le1000$, $10\le J\le200$, with the energies of $D=9$ and 11 matched to that of $D=10$ in each unit; the root-mean-square difference is in Table~\ref{tab:coordinate}. Nothing is fitted.

\begin{table}[!htbp]
\centering\small
\begin{tabular}{@{}lccccccc@{}}
\toprule
 & \multicolumn{3}{c}{Position in units of $1/T_0$} & \multicolumn{4}{c}{Spread across dimensions, in units of} \\
\cmidrule(lr){2-4}\cmidrule(l){5-8}
Feature & $D=9$ & $D=10$ & $D=11$ & $R_s$ & $b_c$ & $\beik$ & $1/T_0$ \\
\midrule
Outer half-absorption & 1.07 & 1.09 & 0.97 & 37\% & 31\% & 14\% & 11\% \\
Outer maximum & 0.80 & 0.82 & 0.74 & 36\% & 30\% & 14\% & 10\% \\
Elastic return & 0.47 & 0.46 & 0.48 & 27\% & & 4\% & 5\% \\
Inner band 1 & 0.31 & 0.29 & 0.31 & 29\% & & 6\% & 6\% \\
\bottomrule
\end{tabular}
\caption{Positions of features at $s=996.58$ in the one-scale solutions, and their spread (range divided by mean) across
dimensions in four units: $R_s$ and $b_c$ leave spreads of about $30\%$, $\beik$ and $1/T_0$ of $4$--$14\%$.}
\label{tab:landmarks}
\end{table}

\begin{table}[!htbp]
\centering\small
\begin{tabular}{@{}lrrrrrr@{}}
\toprule
Points & same $s$ & same $E/T_0$ & same $E\,\beik$ & same $ER_s$ & same $Eb_c$ & $n$ \\
\midrule
All & 0.352 & 0.178 & 0.228 & 0.489 & 0.401 & 1354 \\
Outer, $b>1.1R_s$ & 0.326 & 0.140 & 0.208 & 0.452 & 0.371 & 871 \\
Inner, $b<1.1R_s$ & 0.395 & 0.231 & 0.259 & 0.549 & 0.450 & 483 \\
\midrule
All, $D=10$ four scales (close) & 0.400 & 0.282 & --- & 0.520 & 0.443 & 1354 \\
All, $D=10$ four scales (wide) & 0.502 & 0.422 & --- & 0.594 & 0.535 & 1354 \\
Independent, $N=14$, $\Jmax=80$ & 0.338 & 0.192 & --- & 0.418 & 0.368 & 574 \\
\bottomrule
\end{tabular}
\caption{Root-mean-square difference of the complex $S_J$ between dimensions when energies
are matched as shown. Upper block: one-scale solutions in all three dimensions. Lower block:
the $D=10$ solution replaced by a four-scale truncation (the $D=9$ and 11 solutions remain
one-scale, which raises all entries), and an independent lower-degree calculation.}
\label{tab:coordinate}
\end{table}

$R_s$ and $b_c$ are worse than no rescaling. $1/T_0$ is best and $\beik$ second, in every
subset, and an independent calculation at lower degree gives the same ordering. At this energy $\beik T_0$ is $1.04$--$1.09$ in the
three dimensions, so the two are nearly the same ruler. \textbf{At the energies we reach, $1/T_0$ and $\beik$ are nearly the same
length, and either aligns the features of the three dimensions; $R_s$ and $b_c$ do not.}

\textit{Energy dependence.}
Overlaying the profiles at 40 energies in $300\le s\le3000$ as functions of $\ell/s^p$ and minimizing the spread gives
$p^*=0.58$--$0.64$ in the three dimensions. A feature at fixed $b/R_s$ would give $0.56$--$0.58$ and a fixed length $0.5$: the
profile as a whole moves with energy as a gravitational length does.

\FloatBarrier
\section{The elastic return and the rotating black hole}
\label{sec:inside}
\textit{Elastic return.}
The principal elastic return is the first minimum of $A_J$ inside the outer band. Table~\ref{tab:returns} gives its position, the
elastic probability and the phase in the six solutions: \textbf{the gravitons return with probability $0.95$ or more and a phase
within a few percent of $\pi$}. The same holds throughout $600\le s\le3000$ in the original solutions. The return is prompt. For a
narrow wave packet at fixed $J$ the time delay of the elastically scattered part is~\cite{Smith1960}
\begin{equation}
 \tau_{\mathrm{el}}=\left.\partial_E\arg S_J\right|_J
 =\operatorname{Im}\!\left[\frac{\partial_E S_J}{S_J}\right],
 \label{eq:delay}
\end{equation}
and at the return it is about one hundredth of $R_s$ in all three $D=10$ truncations. At the absorption bands the delay
is longer and is set by the zeros of $S_J$ (Sec.~\ref{sec:bands}, Fig.~\ref{fig:delays}).

\begin{table}[!htbp]
\centering\small
\begin{tabular}{@{}lccccccc@{}}
\toprule
 & \multicolumn{4}{c}{Principal return} & \multicolumn{3}{c}{Phase of $S_J$ in units of $\pi$ at} \\
\cmidrule(lr){2-5}\cmidrule(l){6-8}
Solution & $J$ & $b/R_s$ & $|S_J|^2$ & $|\arg S_J-\pi|/\pi$ & outer band & band 1 & next return \\
\midrule
$D=9$, one scale & 66 & 0.97 & 0.980 & 0.05 & 0.45 & 1.71 & 1.97 \\
$D=10$, one scale & 58 & 0.83 & 0.980 & 0.02 & 0.42 & 1.46 & 1.91 \\
$D=11$, one scale & 54 & 0.75 & 0.947 & 0.03 & 0.48 & 1.44 & 1.88 \\
$D=10$, one scale, finer grid & 58 & 0.83 & 0.975 & 0.02 & & & \\
$D=10$, four scales, close & 60 & 0.85 & 0.997 & 0.01 & 0.69 & 1.60 & 1.92 \\
$D=10$, four scales, wide & 60 & 0.85 & 1.000 & 0.01 & 0.37 & 0.69 & 0.34 \\
\bottomrule
\end{tabular}
\caption{The principal elastic return at $s=996.58$ (first minimum of $A_J$ inward of the outer maximum, read from the computed
even $J$), and the unwrapped phase of $S_J$ followed inward from large $J$. Solutions other than the one-scale one exist for
$D=10$ only.}
\label{tab:returns}
\end{table}

\textit{One cycle, two bands.}
Followed inward at fixed energy, the phase of $S_J$ advances continuously
through the outer band, the principal return and the first inner band
(Table~\ref{tab:returns}): the three belong to one excursion of $S_J$ from $+1$ to $-1$ and
back, with the return at its half-way point. Independent resonances would instead bring $S_J$ back to
$+1$ between bands. The excursion is closer to an ellipse than to the unit circle: the form
$S_J=\cos\theta+\ii\eta\sin\theta$ describes it between the outer band and the first inner band with $\eta$ about one half, and
the time delay it implies agrees with the measured one in each dimension. Measured against the tree-level
eikonal phase at the same $b$, the phase of $S_J$ is about a third at the outer band and a few percent at the return: \textbf{inside
the capture radius the phase is far smaller than one-graviton exchange would give.}

\textit{Relation to the zeros.} The side on which $S_J$ passes the origin is the side of the real $s$ axis on which its
zero lies (Sec.~\ref{sec:bands}). The zeros of the outer band are in the upper half plane in all six solutions. Those of the first
inner band lie close to the real axis and cross it within our energy range; where they cross, the absorption of that band is total.
The sequence $+1$, near zero, $-1$, near zero is common to all six solutions.

\textit{Rotating black hole.}
A singly spinning Myers--Perry black hole~\cite{MyersPerry1986} of mass $E$ and angular
momentum $J$ has rotation parameter $a=(D-2)J/(2E)$ and horizon radius $r_+$ given by
$r_+^{D-5}(r_+^2+a^2)=R_s^{D-3}$. Its temperature is
\begin{equation}
 T=\frac{(D-3)+(D-5)\,a^2/r_+^2}{4\pi r_+\,(1+a^2/r_+^2)} ,
\end{equation}
which at fixed mass has a minimum at $(a/r_+)^2=(D-3)/(D-5)$~\cite{EmparanMyers2003}, the coldest point. In $D$ dimensions
a black hole can rotate independently in $\lfloor(D-1)/2\rfloor$ planes; the angular momentum of a collision lies in one, the
scattering plane. In $D\ge6$ the spin is then unbounded, and beyond the coldest point the horizon flattens into a
pancake~\cite{EmparanMyers2003}. Table~\ref{tab:spins} lists the special spins of this black hole and
Table~\ref{tab:thresholds} the spins of the features of the amplitude. \textbf{The first inner band lies within $9\%$ of the
coldest point in every solution.} In units of $1/T_0$ the coldest point is at nearly the same impact parameter in the three
dimensions, whereas in units of $R_s$ it is not, which is why $1/T_0$ aligns the first inner band across dimensions
(Table~\ref{tab:landmarks}).

\textit{Why one half.}
With $\Omega_H=a/(r_+^2+a^2)$ the horizon angular velocity, $\Omega_Hr_+\le1/2$, with equality at $a=r_+$. As $D\to\infty$, $R_s\to r_+$, and that one spin is at once the coldest point and the onset of the bar-shaped instability, whose marginal mode co-rotates with the horizon \cite{SuzukiTanabe2015,AndradeEmparanLicht2018}. At finite $D$ the condition $\Omega_HR_s=1/2$ has two solutions, one on each side of the coldest point (Table~\ref{tab:spins}). \textbf{The two elastic returns lie close to these two spins: $\Omega_HR_s$ is about one half ($0.49$--$0.54$) at both, in all six solutions.}

\textit{Stability thresholds in $D=9$, 10, 11.}
The bar-mode instability of singly spinning black holes was known up to $D=8$ \cite{ShibataYoshino2010,DiasHartnettSantos2014}; we computed its onset in $D=9$, 10, 11 with the method of Ref.~\cite{Santos2026}, which separates the perturbation equations, after reproducing the published results in lower dimensions (Table~\ref{tab:spins}). At the bar-mode onset the marginal mode co-rotates with the horizon to $10^{-3}$ or better. A black hole
carrying the full energy and angular momentum of the collision is stable against the bar deformation only for
$b\lesssim0.4\,R_s$: \textbf{at the first inner band, the principal return and the outer band it could not be the end state even
classically.} The inner return lies near the bar-mode onset and the principal return near the first axisymmetric onset
(Tables~\ref{tab:spins} and \ref{tab:thresholds}). In $D=10$, the same spin variable $a/R_s\propto J/E^{8/7}$ enters the entropy scaling of small rotating black holes in $\mathrm{AdS}_5\times S^5$~\cite[App.~F.5]{AnandEtAl2026}. When the horizon is much smaller than the AdS radius, the geometry near the hole approaches that of a ten-dimensional flat-space black hole.

\begin{table}[!htbp]
\centering\small
\begin{tabular}{@{}lccccccc@{}}
\toprule
 & \multicolumn{3}{c}{$a/R_s$} & \multicolumn{2}{c}{$\Omega_HR_s$ at onset} & & \\
\cmidrule(lr){2-4}\cmidrule(lr){5-6}
$D$ & bar onset & coldest & axisym.\ onset & bar & axisym. & max $\Omega_HR_s$ & $a/R_s$ where $\Omega_HR_s=\tfrac12$ \\
\midrule
9 & 0.790 & 1.051 & 1.792 & 0.544 & 0.480 & 0.571 & 0.65,\ 1.67 \\
10 & 0.815 & 1.044 & 1.801 & 0.539 & 0.471 & 0.559 & 0.67,\ 1.61 \\
11 & 0.834 & 1.039 & 1.803 & 0.535 & 0.464 & 0.550 & 0.68,\ 1.56 \\
\bottomrule
\end{tabular}
\caption{Special spins of the singly spinning Myers--Perry black hole of fixed mass. The bar-mode onsets are new;
Ref.~\cite{Dias2010} gives $1.795$, $1.798$ ($\pm0.005$) for the axisymmetric onset in $D=10$, 11.}
\label{tab:spins}
\end{table}

\begin{table}[!htbp]
\centering\small
\begin{tabular}{@{}lccc@{}}
\toprule
Solution & Inner return & Band 1 & Principal return \\
\midrule
$D=9$, one scale & 0.72 & 1.05 & 1.64 \\
$D=10$, one scale & 0.68 & 0.95 & 1.54 \\
$D=11$, one scale & 0.66 & 0.97 & 1.55 \\
$D=10$, one scale, finer grid & 0.66 & 0.95 & 1.57 \\
$D=10$, four scales, close & 0.83 & 1.14 & 1.64 \\
$D=10$, four scales, wide & 0.82 & 1.12 & 1.62 \\
\bottomrule
\end{tabular}
\caption{Dimensionless spin $a/R_s=(D-2)J/(2ER_s)$ at the two elastic returns and the first inner
band (medians over the grid energies in $600\le s\le3000$), to be compared with the bar onset, the coldest point and the
axisymmetric onset of Table~\ref{tab:spins}.}
\label{tab:thresholds}
\end{table}

\FloatBarrier
\section{The ladder of inner bands}
\label{sec:bands}
\textit{Band centers.}
On each side of a maximum of $A_J$ we find, by linear interpolation in $J$, where $A_J$ has
fallen halfway to the adjacent minimum; the center is the midpoint. Centers of the elastic
returns are defined likewise from $1-A_J$; the three returns used are the principal one and
the next two inward. Identities are fixed at $s=996.58$ and followed
in energy by continuity.

\textit{Across dimensions.}
Over 11 energies, $755\lesssim s\lesssim1213$, the median of $\sqrt{b_3/b_1}$ in the one-scale solutions is $0.45$--$0.50$ for five definitions of the center (half, quarter and three-quarter height, the maximum, a parabolic fit), for the absorption bands and the elastic returns alike.

\noindent\begin{minipage}[c]{.47\textwidth}
\setlength{\parskip}{5pt}
\textit{Across truncations.}
Figure~\ref{fig:bases}(a) compares the three $D=10$ truncations at one energy. Positions shift; the sequence of three inner
bands is common. The two individual steps are in Table~\ref{tab:steps}; their geometric mean, $\sqrt{b_3/b_1}$, the contraction per band quoted in the Letter, is $0.43$--$0.48$ in every $D=10$ truncation and energy window. \textbf{The first step is about one half; the second is lower in three of the six solutions and not in
the others. Across all our solutions the steps are $0.4$ to $0.5$.}
\end{minipage}\hfill
\begin{minipage}[c]{.50\textwidth}
\centering
\includegraphics[width=\linewidth]{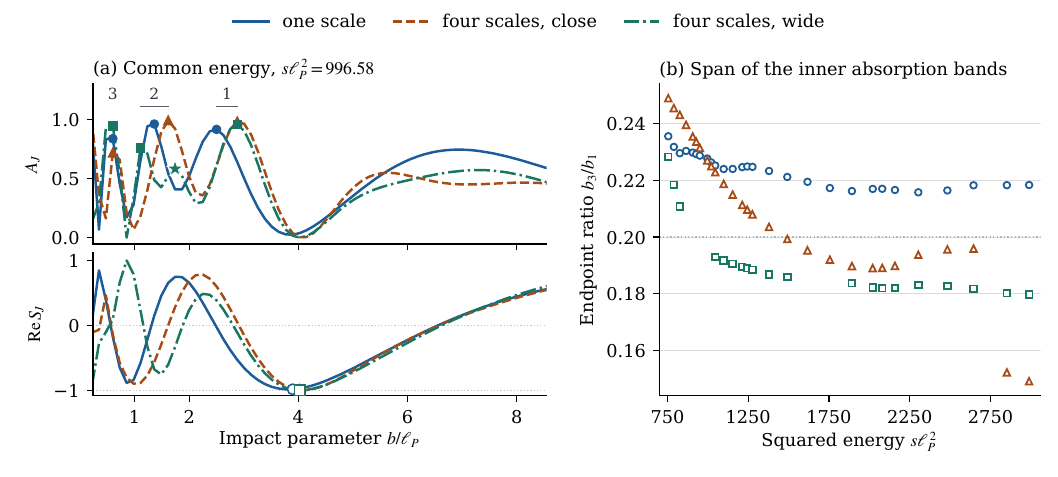}
\captionof{figure}{The three $D=10$ truncations. (a) $A_J$ and $\operatorname{Re}S_J$ at $s=996.58$
against impact parameter. Filled symbols and numbers: inner bands 1--3; open symbols: the
principal elastic return; star: the weak additional maximum. (b) The ratio $b_3/b_1$ at each
grid energy at which all three centers are measured.}
\label{fig:bases}
\end{minipage}

\begin{table}[!htbp]
\centering\footnotesize
\begin{tabular}{@{}lcccc@{}}
\toprule
 & \multicolumn{2}{c}{$600\le s\le3000$} & \multicolumn{2}{c}{$997\lesssim s\lesssim2989$} \\
Solution & $b_2/b_1$ & $b_3/b_2$ & $b_2/b_1$ & $b_3/b_2$ \\
\midrule
$D=9$, one scale & 0.50 & 0.43 & & \\
$D=10$, one scale & 0.51 & 0.43 & & \\
$D=11$, one scale & 0.46 & 0.47 & & \\
$D=10$, one scale, finer grid & 0.49 & 0.45 & 0.474 & 0.457 \\
$D=10$, four scales, close & 0.53 & 0.40 & 0.535 & 0.372 \\
$D=10$, four scales, wide & & & 0.414 & 0.448 \\
\bottomrule
\end{tabular}
\caption{Medians of the two steps between the three inner bands. Left: grid energies. Right: 57 energies between grid points, common to the three $D=10$ truncations.}
\label{tab:steps}
\end{table}

\textit{Resonances (Fig.~3 of the Letter).}
The partial waves are continued to complex $s$ from the upper side of the physical cut by
evaluating the ansatz directly (160-bit arithmetic, 400 Gauss nodes in the scattering angle);
on the real axis the continuation reproduces the stored $S_J$ to one part in $10^{11}$. Zeros
$s_z$ of $S_J$ are found by Newton iteration from every minimum of $|S_J|$ below $0.7$ on the
real grid, $1\le s\le1600$, $J\le160$, and then continued to $J\pm2$ until no new zero
appears. This gives 127, 114 and 90 zeros in $D=9$, 10, 11 in the one-scale solutions. \textbf{The zeros line up
along the absorption bands, at the same $bT_0$ in the three dimensions} (Table~\ref{tab:res}). For purely elastic scattering a zero
at $s_z$ implies a pole at $s_z^*$ on the second sheet (the continuation of $S_J$ through the real axis); with absorption present
that relation is only approximate, which is the sense in which the Letter calls the zeros resonances. Most zeros lie above the
real axis; on the inner lines some lie below it, and where a line crosses the real axis the absorption is total.

\begin{table}[!htbp]
\centering\small
\begin{tabular}{@{}llccc@{}}
\toprule
Line & & $D=9$ & $D=10$ & $D=11$ \\
\midrule
Outer band & $bT_0$ & 0.78 & 0.80 & 0.74 \\
 & $|{\rm Im}\,s_z|/{\rm Re}\,s_z$ & 0.26 & 0.35 & 0.17 \\
Band 1 & $bT_0$ & 0.305 & 0.288 & 0.303 \\
 & $|{\rm Im}\,s_z|/{\rm Re}\,s_z$ & 0.11 & 0.17 & 0.22 \\
Band 2 & $bT_0$ & 0.145 & 0.152 & 0.146 \\
 & $|{\rm Im}\,s_z|/{\rm Re}\,s_z$ & 0.31 & 0.23 & 0.11 \\
\bottomrule
\end{tabular}
\caption{Lines of zeros of the one-scale solutions: medians over the zeros with
$400\le{\rm Re}\,s_z\le1600$ (43/44/30 zeros on the outer band, 17/14/14 on band 1 and 8/9/6
on band 2). Positions use $b=2\ell/\sqrt{{\rm Re}\,s_z}$.}
\label{tab:res}
\end{table}

\textit{Zeros and time delays.}
The zeros also fix the elastic time delay of Eq.~\eqref{eq:delay}. Near an isolated zero
$s_z=s_r+\ii\gamma$ at fixed $J$, $S_J=c(s)\,(s-s_z)$ with $c$ smooth, so the phase turns by
$\pi\,{\rm sgn}\,\gamma$ across a Lorentzian of width $|\gamma|$ and, with
$\partial_E=2\sqrt{s}\,\partial_s$,
\begin{equation}
 \tau_{\rm el}\simeq\frac{2\sqrt{s}\,\gamma}{(s-s_r)^2+\gamma^2},\qquad
 \tau_{\rm el}(s_r)=\frac{2}{\Gamma_z}\,{\rm sgn}\,\gamma,\qquad
 \Gamma_z=\frac{|\gamma|}{\sqrt{s_r}}.
 \label{eq:zero_delay}
\end{equation}

\begin{wrapfigure}{r}{.34\textwidth}
\vspace{-10pt}\centering
\includegraphics[width=\linewidth]{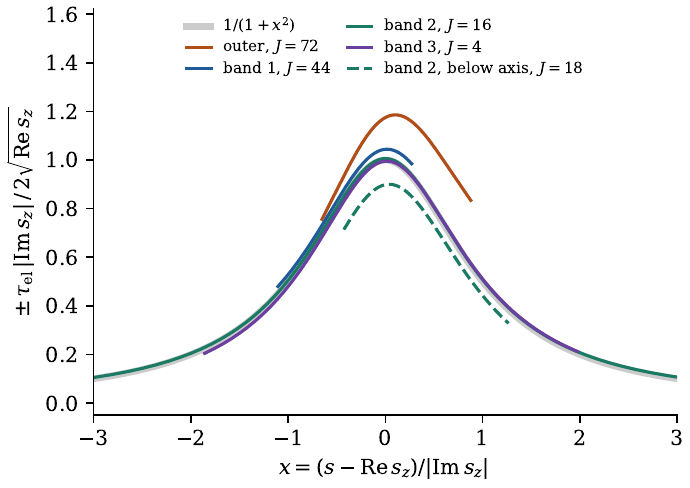}
\caption{Elastic time delay at fixed $J$ near a zero of $S_J$ on each band (original one-scale $D=10$ solution), with $s$ measured from ${\rm Re}\,s_z$ in units of $|{\rm Im}\,s_z|$ and the delay in units of $2/\Gamma_z$. Dashed: a zero below the real axis, shown with reversed sign. Grey: Eq.~\eqref{eq:zero_delay}.}
\label{fig:delays}
\vspace{-8pt}
\end{wrapfigure}
\textit{Delay or advance.} $\Gamma_z$ is twice the distance of the zero from the real axis in energy, $\Gamma_z\simeq2|{\rm Im}\sqrt{s_z}|$, not the width of
a resonance: in an isolated-resonance model with escape width $\Gamma_e$ into two gravitons and spreading width $\Gamma_s$ into
everything else~\cite{Feshbach1967}, $\Gamma_z=|\Gamma_e-\Gamma_s|\le\Gamma_e+\Gamma_s$. The elastic wave is delayed when return to two gravitons is faster than loss to other channels (zero above the axis), advanced when loss is faster (zero below), and wholly absorbed when the two rates are equal (zero on the axis), as for any absorbing resonator~\cite{ChongCPA2010,ChenAnlageFyodorov2021}. \textbf{An advance here signals that loss has overtaken return, not a repulsion or a signal arriving early}: it occurs where $|S_J|$ is small and is resonant in energy, the pole stays below the axis, and where the amplitude is nearly elastic, at the returns, the delay is positive. (In the eikonal regime, where $S_J$ is a pure phase, an advance would signal acausality~\cite{Camanho2016}.) The zeros of the first inner band cross the axis as the energy rises (Sec.~\ref{sec:inside}): loss overtakes return there first.

\textit{Test on one solution.} Figure~\ref{fig:delays} tests Eq.~\eqref{eq:zero_delay} on the original one-scale $D=10$ solution. On one partial wave
of each band the delay follows the Lorentzian of Eq.~\eqref{eq:zero_delay}: its extremum equals $2/\Gamma_z$ to within $20\%$ on
the outer band and $5\%$ on bands 1--3, and it is negative, with about the same size, where the zero is below the axis (an advance of $0.09\,R_s$ at $J=18$). Both the delay and the advance grow as a zero nears the axis, where the elastic wave vanishes. Along
band 1 the delay is typically a tenth of $R_s$, ten times that at the principal return; close to a zero on the axis it is longer (about $2R_s$ at $J=16$), but this is the delay of an elastic wave that has almost vanished, and the lifetime of the states is given by the width of the bands, below, not by it.

\textit{Comparison with black hole resonances.} Black hole resonances would give
$\dd\delta_\ell/\dd E\sim R_s$~\cite[Sec.~5.1]{GiddingsPorto}; the doorway states of Sec.~\ref{sec:uv} are at least an order of
magnitude broader.

\textit{Width of the bands.} The distance of a zero from the real axis is a difference of widths, so we measure the width of
a band directly: at fixed $J$, the full width at half maximum $\Delta E$ of $A_J$ in energy, for every maximum that falls
to half height on both sides within $s\le3000$ (one-scale solutions). On the outer band and on band 1, in the three
dimensions, \textbf{a band is about half as wide as its energy (median $E/\Delta E=2.0$--$2.7$)}, with only a weak trend in energy:
$\Delta E/E$ varies as $s^{-0.02}$ to $s^{+0.14}$, where a width set by $1/R_s$ or by the inverse radius of the band would
give $s^{-0.57}$. The relative width is thus nearly constant, as on a self-similar ladder. At fixed energy the bands occupy
$0.6$--$0.75$ of their spacing in $\ln J$: the ladder is only just resolved.

\textit{Loss of coherence.} To see how much of this structure survives a loss of coherence we average the complex
amplitude over energy with a Lorentzian of half-width $\epsilon E$ ($D=10$, $s\simeq10^3$). The absorption
$1-|\langle S_J\rangle|^2$ at the principal return, $0.02$ without averaging, becomes $0.19$, $0.48$, $0.83$ for $\epsilon=0.03$,
$0.10$, $0.30$: \textbf{averaging over ten percent in energy half fills the return, and over thirty percent the interior is
close to a black disk}. Averaging the absorption itself fills it less than half as much, so most of the effect is loss of
coherence between neighboring energies.

\textit{Rigidity.}
A feature controlled by vacuum gravity alone sits at fixed $b/R_s$. Table~\ref{tab:rigid}
gives the fitted slopes $\dd\ln(b/R_s)/\dd\ln s$ over $600\le s\le3000$, where the positions vary smoothly with energy. A fixed length gives $-0.07$ in $D=10$ and a feature at
fixed $J$ $-0.57$. The first inner band nearly complies. \textbf{All inner-band slopes are negative, and in each truncation at
least one deep band falls much faster than a fixed length}: band 2 in the one-scale truncation, band 3 in the four-scale ones.

\begin{table}[!htbp]
\centering\small
\begin{tabular}{@{}lrrrrr@{}}
\toprule
$D=10$ truncation & Outer band & Elastic return & Band 1 & Band 2 & Band 3 \\
\midrule
one scale, original grid & $+0.091$ & $+0.066$ & $-0.034$ & $-0.221$ & $-0.128$ \\
one scale & $+0.085$ & $+0.067$ & $-0.036$ & $-0.214$ & $-0.102$ \\
four scales, close & $-0.123$ & $-0.045$ & $-0.067$ & $-0.070$ & $-0.420$ \\
four scales, wide & $+0.123$ & $+0.030$ & $-0.094$ & $-0.040$ & $-0.333$ \\
\midrule
position at $s=996.58$, one scale ($b/R_s$) & 1.47 & 0.82 & 0.53 & 0.28 & 0.12 \\
\bottomrule
\end{tabular}
\caption{Slopes $\dd\ln(b/R_s)/\dd\ln s$ of the tracked features, $600\le s\le3000$. Zero is a
rigid gravitational feature; $-0.071$ a fixed length. Statistical errors of the fits are
below $0.01$ except for band 3 ($0.01$--$0.03$).}
\label{tab:rigid}
\end{table}

\textit{Extrapolation.}
At $b\sim R_s$ the leading string correction shifts the eikonal phase of Einstein gravity by an amount of order $\ell_s^6R_s^{D-8}$, which grows with energy for $D>8$: the elastic phase is never fixed by Einstein gravity alone. The absorption is instead an order-one function of $b/R_s$ whose corrections vanish as $(\ell_s/R_s)^6$, so we expect the location of the absorption in units of $R_s$, and not the phases, to extrapolate. Within $s\le3000$ the phase of $S_J$ indeed stays of order $\pi$ inside $2R_s$, where the eikonal phase is $10^2$--$10^3$.

\noindent\begin{minipage}[c]{.56\textwidth}
\setlength{\parskip}{5pt}
\textit{Emergence of the bands.}
Figure~\ref{fig:replay} shows the absorption at successive intermediate iterates of the
optimizer for the wide four-scale truncation. The sequence is solver iterations, not a physical
evolution. Far from the optimum the low-$J$ region is uniformly absorbing; the elastic
returns open and the bands separate only as $\alpha$ approaches its minimum.
\end{minipage}\hfill
\begin{minipage}[c]{.40\textwidth}
\centering
\includegraphics[width=.82\linewidth]{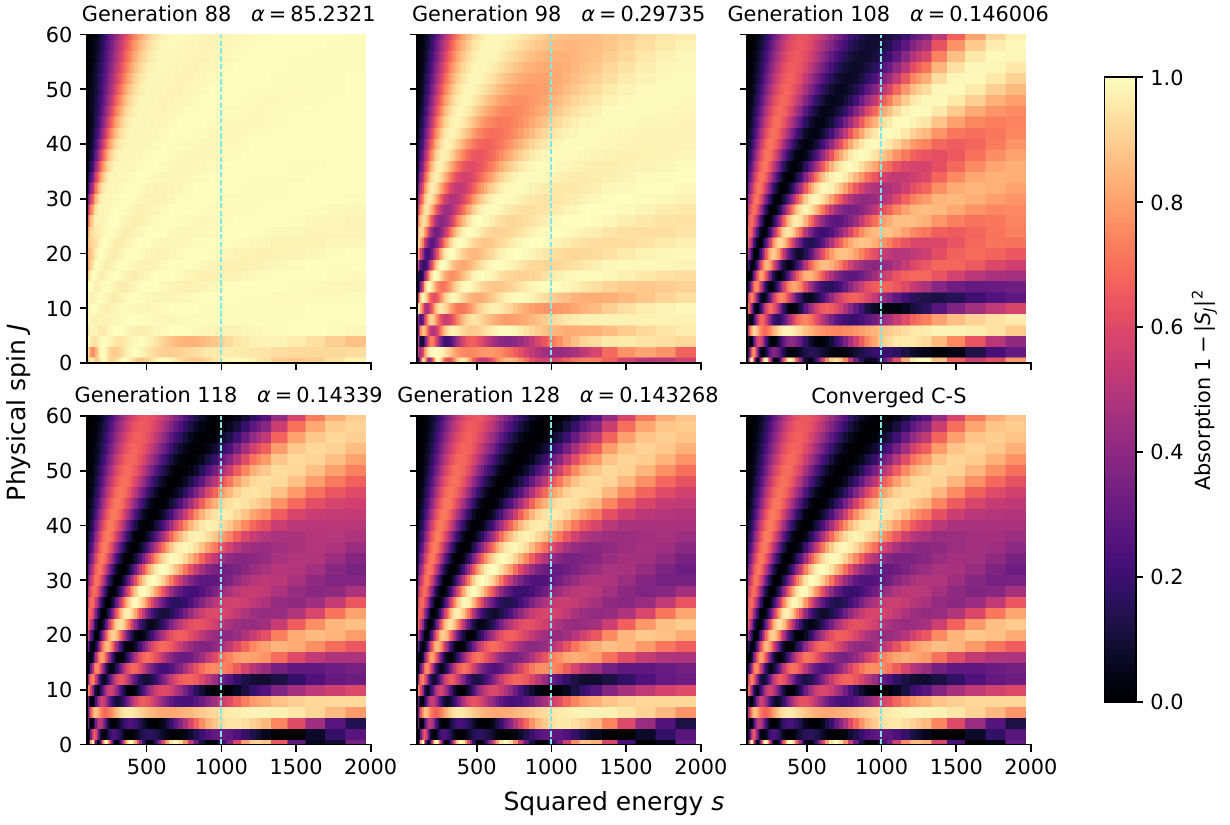}
\captionof{figure}{Absorption at five intermediate states of the optimization and at the final
solution ($D=10$, four scales, wide), in order of decreasing $\alpha$. The dashed line marks
$s=996.58$.}
\label{fig:replay}
\end{minipage}

\FloatBarrier
\section{Collapse at the threshold: Einstein evolutions and light rays}
\label{sec:geometry}
Data below the threshold of collapse disperse to flat space, data
above it form a black hole; tuned to the threshold, the evolution passes through a sequence
of ever smaller foci (discrete self-similarity). Three contractions per focus are measured (Table~\ref{tab:geometry}):
\textbf{the focal width shrinks to about $0.3$ of its value, the interval of central proper time to about $0.37$, and the incoming
impact parameter of the light ray that turns at the focus, the one compared with the bands, to about one half.}

\begin{wrapfigure}{r}{.38\textwidth}
\vspace{-10pt}\centering
\includegraphics[width=\linewidth]{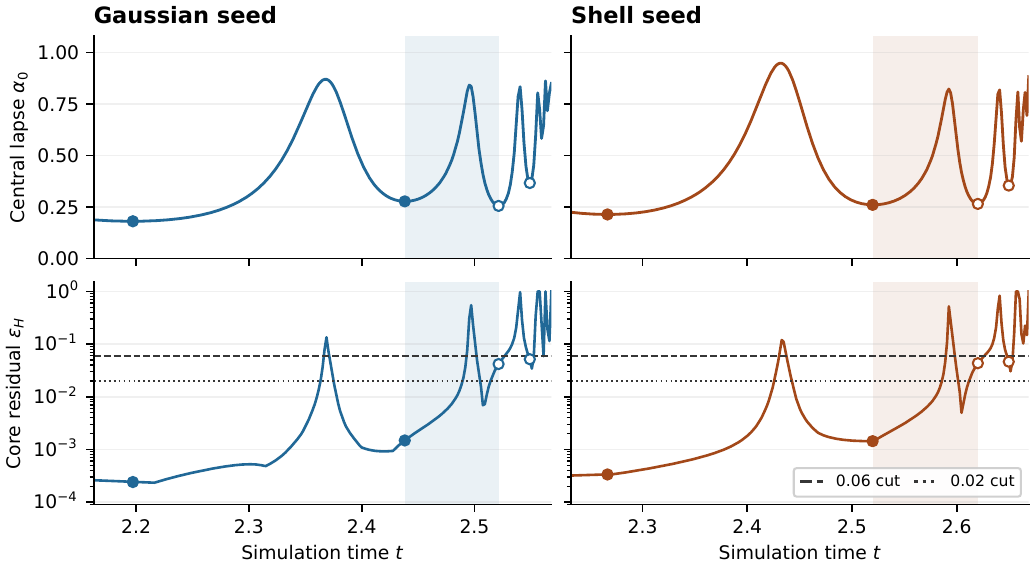}
\caption{$D=10$, fine grid. Top: central lapse; each dip is a focus. Bottom:
$\epsilon_H$. Filled markers: foci with $\epsilon_H<0.02$; open:
$0.02<\epsilon_H<0.06$. Shaded: the step of Table~\ref{tab:geometry}.}
\label{fig:focusing}
\vspace{-8pt}
\end{wrapfigure}
\textit{Foci.}
A focus is a minimum of the central lapse $\lap$ (the rate of proper time per unit coordinate time at the center) below $0.5$; its width $\lambda$ is the proper transverse distance at which the lapse has recovered halfway to one (Fig.~\ref{fig:focusing}). \textbf{The ratio of successive intervals of central proper time is the same to $5\%$ over three dimensions and two initial profiles} (Table~\ref{tab:geometry}): this is the evidence for discrete self-similarity and for independence of the initial data.

\textit{Light rays.}
In the metric of Eq.~\eqref{eq:metric} below, a light ray in the plane $z=0$ with angular momentum $L$ has energy
$h=\lap\sqrt{\gamma^{xx}p_x^2+L^2/R_{\mathrm{orb}}^2}$ with respect to coordinate time. For
each focus we take the ray that turns ($p_x=0$) at that time at proper distance
$c\lambda$ from the center and integrate it backward to the weak-field region, where
$b_{\mathrm{in}}=L/h_{\mathrm{in}}$. At the turning point
$b_{\mathrm{in}}/R_{\mathrm{turn}}=(h_{\mathrm{turn}}/\lap)/h_{\mathrm{in}}$, the blueshift
of the ray; it grows from one focus to the next, which is why $b_{\rm in}$ contracts
less than the widths.

\begin{table}[!htbp]
\centering\small
\begin{tabular}{@{}llrrrrr|rrr@{}}
\toprule
 & & & \multicolumn{4}{c|}{Fine grid} & \multicolumn{3}{c}{Medium grid, same step} \\
\cmidrule(lr){4-7}\cmidrule(l){8-10}
$D$ & Profile & $p_*$ & Width & Ray $c=1$ & Ray $c=3$ & Time & Ray $c=1$ & Ray $c=3$ & Time \\
\midrule
9  & Gaussian & 1.156589 & 0.305 & 0.508 & 0.508 & 0.384 & ---  & ---  & --- \\
9  & Shell    & 0.02094 & 0.295 & 0.519 & 0.497 & 0.371 & ---  & ---  & --- \\
10 & Gaussian & 1.011560 & 0.335 & 0.532 & 0.528 & 0.379 & 0.543 & 0.548 & 0.422 \\
10 & Shell    & 0.01491 & 0.293 & 0.503 & 0.482 & 0.371 & ---  & ---  & --- \\
11 & Gaussian & 0.900217 & 0.320 & 0.502 & 0.503 & 0.376 & 0.541 & 0.541 & 0.419 \\
11 & Shell    & 0.01103 & 0.273 & 0.467 & 0.449 & 0.366 & 0.514 & 0.491 & 0.404 \\
\bottomrule
\end{tabular}
\caption{Contraction from one focus to the next (the late step with the largest
contraction of the width): ratios of the width, of the incoming impact parameter of rays
turning at $c\lambda$, and of the central proper-time intervals; $p_*$ is the threshold amplitude on the fine grid. Dashes: the step fails the
criterion on the medium grid.}
\label{tab:geometry}
\end{table}

\textit{Compactness.}
For the closed surfaces $z^2+x^2=\text{const}$ around the center we evaluate the compactness $\mathcal C$ of End Matter B of the
Letter from the stored metric, with the extrinsic curvature obtained from $\partial_t\gamma_{ij}$ and the average taken over the
surface. With $s^i$ the outward unit normal within the slice and vanishing mean extrinsic curvature,
$\theta_\pm=\pm D_is^i+K_{ij}s^is^j$, so that $\theta_+\theta_-=-(D-2)^2/r^2$ for a round sphere in flat space and
$-(D-2)^2[1-(R_s/r)^{D-3}]/r^2$ on a static slice outside a black hole. In $D=10$ (Gaussian profile) $\mathcal C$ has one maximum
per focus, at the minima of the central lapse, of height $0.05$--$0.11$, and nearly vanishes in between. After the first step, which is the approach to the self-similar regime, the area radius of the peak contracts by $0.33$--$0.37$ per focus and the impact parameter of the ray turning there by $0.50$--$0.57$.
\textbf{No surface examined is trapped}: that requires $\mathcal C>1$.

\textit{Profile overlap.} Self-similarity is supported by more than the timing. In $D=10$ (Gaussian profile) we compare the
squared extrinsic curvature of the time slice, made scale-free as $K_{ij}K^{ij}(\tau_*-\tau)^2$, along the axis and in the
transverse plane at different foci, allowing one rescaling of lengths. It repeats after two foci, the deformation changing sign
from one focus to the next. The mismatch, the root-mean-square difference of the two profiles relative to their root-mean-square
value between $0.3$ and $8$ focal widths from the center, is $4\%$ for foci 1 and 3 at a rescaling of $0.134$, equal to the ratio
of times over these two steps, $0.132$ (about $0.37^2$).

\textit{Numerical method.}
The evolutions with the symmetry of a head-on collision use the metric
\begin{equation}
 \dd s^2=-\lap^2\dd t^2+\gamma_{ab}\dd x^a\dd x^b
           +R_{\mathrm{orb}}^2\dd\Omega_{D-3}^2,\qquad (x^a)=(z,x),
 \label{eq:metric}
\end{equation}
with zero shift; $z$ runs along the
axis, $x$ is the transverse radius, $\gamma_{ab}$ the spatial metric, $R_{\rm orb}$ the areal
radius of the transverse sphere and $\lap$ the lapse. Initial data are at rest at $t=0$ (time symmetric), with the spatial metric,
up to an overall position-dependent (conformal) factor, stretched by $e^{2Q}$ along
$z$ and $e^{-2Q/(D-2)}$ transversally, $r^2=z^2+x^2$, and
\begin{equation}
 Q_{\rm Gaussian}=p\,x^2e^{-r^2},\qquad
 Q_{\rm shell}=p\,x^2e^{-(r-1.5)^2/0.5^2};
\end{equation}
here $p$ is the amplitude. The Hamiltonian constraint is solved for the conformal factor. The grid has $128^2$ points on
$0\le z,x\le10$, concentrated toward the origin by a coordinate map (central spacing $0.0078$
for the medium grid and $0.0023$ for the fine grid). We evolve the conformal (BSSN) form of the equations
standard in numerical relativity~\cite{BaumgarteShapiro1999}, reduced by the symmetry, with
maximal slicing, a flux-conserving treatment of the axis cells and Kreiss--Oliger dissipation. The amplitude $p$ is bisected between dispersal and collapse,
the latter identified by the central lapse falling below $0.005$. The results use the
Gaussian and shell evolutions closest to threshold on the dispersing side. Numerical error is monitored by $\epsilon_H=\max|H|/\max(|{}^{(D-1)}R|+K_{ij}K^{ij})$ within about $3\lambda$ of the center, with $H$ the residual of the Hamiltonian constraint, ${}^{(D-1)}R$ the spatial curvature scalar and $K_{ij}$ the extrinsic curvature; a step between consecutive foci is kept if $\epsilon_H<0.06$ at both.

\FloatBarrier
\section{Reading the interior}
\label{sec:uv}
\textit{The interior is not black.}
A Schwarzschild--Tangherlini black hole of mass $E$ has entropy $S_{\rm BH}=4\pi ER_s/(D-2)$, more than $200$ at our
reference energy, and a black disk would have $A_J=1$ for all $b<b_c$. In our solutions the mean of $A_J$ over the partial
waves with $b<b_c$ is about one half ($0.43$--$0.58$; this is the mean quoted in the Letter), and over $b<R_s$ it is lower
still. \textbf{Even complete absorption would not show a black hole. Absorption says only that the two gravitons did not come
back as two gravitons; it says neither how long the energy stays nor how many states it goes into.} $A_J=1$ needs only one broad
state whose rates of escape (measured by escape widths) and of loss (measured by spreading widths) to other channels are equal, as on the first inner band where its zeros cross the
real axis, and averaging over a few tens of percent in energy makes the whole interior nearly black
(Sec.~\ref{sec:bands}). A black hole would instead hold the energy for at least a time $R_s$, in densely spaced narrow
states; the states seen here live about a hundredth of that. Together with
the elastic return and the single cycle shared by two bands (Sec.~\ref{sec:inside}), this
is what we mean by doorway states~\cite{Feshbach1967}: in nuclear reactions, simple
configurations that couple directly to the entrance channel, seen as broad resonances with
an escape width back to that channel and a spreading width into the dense compound states.
In that language the zeros of the outer band, always in the upper half plane, have the
escape width larger than the spreading width, and those of the first inner band, where they cross the
real axis, have the two equal. We see no sign of the long-lived, densely spaced (compound)
states a black hole would supply.

\textit{Comparison with a weakly coupled string.}
The lowest zeros of $S_J$ continue the line of the outer band down to $J=0$: a $J=0$ zero at $s\simeq3$ in all three
dimensions, followed by $J=2$, 4, 6, 8 at increasing energy. Two further lines start higher up. A weakly coupled string would have, at each mass, a tower of states with spins $J$, $J-2$, \ldots, 0, and a leading sequence with mass squared linear in spin, $\dd s/\dd J=2/\alpha'\simeq1.5$ at the reference coupling of Fig.~1 of the Letter. Here there are no such towers: at a given energy there is one zero on each line, at well-separated spins, and zeros of neighboring spin never share an energy; the slope is larger and grows with spin, from $2.5$ to $6$--$10$. The $J=0$ zero lies
close to $4/\alpha'=2.96$ at that coupling, but it is at the same place in $D=11$; a narrow
scalar resonance at Planckian energy is found in single graviton exchange made unitary
\cite{Blas2022,BlasJHEP2022}. Nor is the smooth absorption that overlapping levels would give seen at the elastic returns, where
$A_J$ falls to a few percent.

\textit{Power counting.}
With maximal supersymmetry the leading correction to the Einstein action is quartic in the
curvature, suppressed by $\ell_s^6$. On a self-similar sequence of scales
$r_n\propto e^{-n\Delta}$, with $\Delta$ the period defined in the Letter, its size relative to the Einstein terms grows as
$(\ell_s/r_n)^6$, by $e^{6\Delta}=56$ per focus for $\Delta=0.67$, the period of the radial control. Whatever its initial
size, it is of order one within a few foci. The inner bands have impact parameters of the order of the string spreading radius
(band 1 is at $b\simeq2.5$ and $b_{\rm str}\simeq3.1$ in $D=10$ at $s=996.58$).

\FloatBarrier
\section{Limitations and checks}
\label{sec:limits}
The statements of Secs.~\ref{sec:conventions}--\ref{sec:uv} are subject to the following limitations, listed by section. None
changes the features named in bold above.

\textit{Amplitudes (Sec.~\ref{sec:conventions}).}
The solutions are approximately, not exactly, unitary (Table~\ref{tab:unitarity}); where a computed $A_J$ is negative we keep it.
We use no data above $s=3000$. Raising $\Jmax$ from 360 to 400 changes $S_J$ by $0.008$ (root mean square), and a one-scale
$D=10$ calculation at $N=30$ leaves the first inner band at the same $J$ and the two steps at $0.50$ and $0.54$. Each $N$ and each
truncation defines its own extremal amplitude; we have not extrapolated and quote no convergence error. Because unitarity is
imposed on a finite set of spins and energies the minimum of $\alpha$ is not a rigorous bound, which is how the close truncation
can lie below the type IIB minimum. The estimate of $\beta$ rests on fits that scatter by a factor of two. Truncations other than
the one-scale one were computed for $D=10$ only.

\begin{table}[!htbp]
\centering\small
\begin{tabular}{@{}p{.36\linewidth}p{.20\linewidth}p{.38\linewidth}@{}}
\toprule
Check & Solutions & Result \\
\midrule
Grid points re-evaluated with 150 digits & three $D=10$ truncations & all 107,937 pass; independent 320-bit evaluation agrees to $6\times10^{-13}$ \\
Between grid energies, $J\le400$, $600\lesssim s\lesssim3100$ (99 energies) & one scale, close, wide & largest $|S_J|-1$: $0.0007$, $0.0010$, $0.0086$ \\
Above the cutoff, $402\le J\le1200$ (eight energies) & three $D=10$ truncations & excess below $3\times10^{-5}$ up to $s=3000$; large by $s=10^4$ \\
Angular positivity on 88 sets of directions not used in the optimization & one scale, close, wide & fails for 6, 0, 20 sets \\
Between grid energies, all even $J$ & original $D=9$, 10, 11 & 13, 75, 3 points with $A_J<-10^{-8}$; largest $-0.015$, $-0.003$, $-0.0002$, at $s=52$, 37, 2875 \\
\bottomrule
\end{tabular}
\caption{Tests of unitarity away from the points at which it is imposed.}
\label{tab:unitarity}
\end{table}

\textit{Outside the capture radius (Sec.~\ref{sec:outer}).}
The comparison with the eikonal phase tests single-graviton exchange and $b=2\ell/E$, not the exponentiation of the phase: where
the two agree the phase is $0.05$ or less. The string spreading radius is a reference scale; tidal excitation of strings may set
in further out~\cite{GiddingsGrossMaharana2007}. $1/T_0$ and $\beik$ differ in how they grow with energy ($s^{0.08}$ to
$s^{0.12}$ relative to each other), a sharper test than the alignment across dimensions; over our range it does not decide.

\textit{Elastic return and rotating black hole (Sec.~\ref{sec:inside}).}
Whether $S_J$ encircles the origin is not robust: in the wide truncation the phase runs back after the return
(Table~\ref{tab:returns}). The comparison with the rotating black hole assigns all of the energy and angular momentum to it. The
inner return lies $9$--$21\%$ below the bar-mode onset in the one-scale solutions (within $2\%$ in the four-scale ones) and the
principal return $9$--$15\%$ below the axisymmetric onset; the truncation moves the features by a comparable amount. The rule
$\Omega_HR_s\simeq1/2$ is motivated, not derived, by the large-$D$ limit, and we have no derivation that links a marginal mode of
a black hole that does not form to an elastic return. The threshold computation follows two modes and reproduces the published
onsets~\cite{Santos2026,DiasHartnettSantos2014,Dias2010}.

\textit{Ladder (Sec.~\ref{sec:bands}).}
Band 3 sits at $J\simeq6$, where the angular momentum is coarse. The wide truncation has a weak additional maximum (star in
Fig.~\ref{fig:bases}) that we do not count; counting it would give steps of about $0.6$, $0.7$, $0.5$. The steps change by up to
$0.03$ with the energy window and the definition of the center. The search for zeros was run for the one-scale solutions only and
is not exhaustive; between truncations the real parts of the zeros agree to about $10\%$, the imaginary parts to about $50\%$.
The width of a band in energy is a proxy for the width of its states, and the energy averaging is imposed by hand. Evaluated above
the checked range, up to $s=10^4$, the first inner band is described better by a fixed length than by a fixed fraction of $R_s$.

\textit{Collapse at the threshold (Sec.~\ref{sec:geometry}).}
The code reproduces a known case: with the twist of the Hopf fibration added, it gives in $D=5$ the published period ($0.466$
against $0.47$~\cite{BizonD5}). The first three foci are stable over three grids. The last step, on which the ray ratios rest, is
not converged: the timing ratio is $0.37$--$0.38$ on the fine grid and $0.40$--$0.42$ on the medium one, the normalized constraint
error is of order one between foci, and the ray ratios move by up to $0.05$ with the grid and $0.08$ with the choice of ray. The
contraction of about one half is thus a measurement over one or two steps. The spacetimes carry no angular momentum, and a ray
gives an impact parameter but no amplitude or phase. The compactness is evaluated on coordinate spheres of one slicing, in $D=10$
only; its last focus is beyond the converged part, and pointwise the outgoing expansion does become negative on part of some
surfaces. The profile overlap worsens to $5$--$15\%$ for the later pairs of foci.

\textit{Reading the interior (Sec.~\ref{sec:uv}).}
The zeros are broad, so coincidences in energy can be excluded only to within their width. At a string coupling of order one the spectrum is not known, so the comparison of Sec.~\ref{sec:uv} does not test string theory
at the reference coupling. In the power counting $r$ is a local curvature radius, not an impact parameter, and its contraction in
the collision evolutions was not measured.

\FloatBarrier
\section{Data and code}
\label{sec:reproduction}
The archived partial waves, evolution records and scripts will be available at \url{https://github.com/diptarkadas/blackholes}.

\ASedit{\path{code/supplement_records.json} identifies the archived solutions by checksum, and \path{code/supplement_scripts_readme.md} lists the script that draws each figure and computes each table of the Letter and of this supplement.}

\renewcommand{\bibfont}{\footnotesize}\setlength{\bibsep}{0pt}
\begin{multicols}{2}
\bibliographystyle{apsrev4-1}
\bibliography{references,references_added,internal_method_refs}
\end{multicols}